\documentclass[11pt]{article}
\usepackage{fullpage}
\usepackage[utf8]{inputenc}
\usepackage{algorithm}
\usepackage{algorithmic}
\usepackage{amsfonts}
\usepackage{graphicx}
\usepackage{mathrsfs}
\usepackage{amssymb}
\usepackage{amsmath}
\usepackage{bbm}
\usepackage{cite}
\usepackage{xcolor}
\usepackage{mathtools}
\usepackage{enumerate}
\usepackage{comment} 
\usepackage{chngcntr}
\usepackage{tikz}
\usepackage{outlines}
\usepackage{amsmath,amsfonts,amssymb,amsthm,epsfig,epstopdf,titling,url,array}
\usepackage{dsfont}
\usepackage{caption}
\usepackage{nicefrac}
\newcommand*\samethanks[1][\value{footnote}]{\footnotemark[#1]}
\usepackage[normalem]{ulem} %

\usepackage{thmtools}
\usepackage{thm-restate}

\usepackage[hidelinks,hypertexnames=false]{hyperref}
\usepackage[nameinlink,capitalise]{cleveref}
\usepackage{url}            %
\usepackage{footnotebackref}
\hypersetup{
	colorlinks,
	linkcolor={blue},
	citecolor={violet},
	urlcolor={blue}
}

    \newtheorem{theorem}{Theorem}[section]
    \newtheorem{lemma}[theorem]{Lemma}
    \newtheorem{definition}[theorem]{Definition}
    \newtheorem{proposition}[theorem]{Proposition}
    \newtheorem{claim}[theorem]{Claim}
    \newtheorem{corollary}[theorem]{Corollary}

    \newtheorem{remark}[theorem]{Remark}

    \newtheorem*{theorem*}{Theorem}

    \Crefname{claim}{Claim}{Claims}

\newcommand{\eps}{\varepsilon}

\date{}
\begin{document}
\newcommand{\poly}{\mathrm{poly}}
\newcommand{\cl}{\mathrm{cl}}
\newcommand{\polylog}{\mathrm{polylog}}
\newcommand{\supp}{\textsc{Supp}}
\newcommand{\bitset}{\{0,1\}}
\newcommand{\NP}{\mathrm{NP}}
\newcommand{\N}{\mathbb{N}}
\newcommand{\NC}{\mathrm{NC}}
\newcommand{\SC}{\mathrm{SC}}
\newcommand{\expect}{\mathbb{E}}
\newcommand{\prob}{\mathrm{Pr}}
\newcommand{\xor}{\oplus}
\newcommand{\cP}{\calP}
\newcommand{\cL}{\calL}
\newcommand{\calL}{\mathscr{L}}
\newcommand{\calE}{\mathscr{E}}
\newcommand{\calP}{\mathscr{P}}
\newcommand{\calF}{\mathscr{F}}
\newcommand{\R}{\mathbb{R}}
\newcommand{\local}{\mathrm{local}}
\newcommand{\mright}{\mathrm{right}}
\newcommand{\Cright}{C_\mathrm{right}}
\newcommand{\Bright}{\beta_\mathrm{right}}
\newcommand{\mglobal}{\mathrm{global}}
\newcommand{\Cglobal}{C_\mathrm{global}}
\newcommand{\Bglobal}{\beta_\mathrm{global}}
\newcommand{\flocal}{f_{\local}}
\newcommand{\Clocal}{C_{\local}}
\newcommand{\agr}{\mathrm{Agr}}
\newcommand{\cbar}{\overline{c}}
\newcommand{\abs}[1]{\lvert #1 \rvert}
\newcommand{\F}{\mathbb{F}}
\newcommand{\Z}{\mathbb{Z}}
\newcommand{\E}{\mathbb{E}}
\newcommand{\vol}{\mathrm{Vol}}
\renewcommand{\epsilon}{\eps}
\newcommand{\cC}{\mathcal{C}}
\newcommand{\acc}{\mathrm{acc}}
\newcommand{\rej}{\mathrm{rej}}
\newcommand{\ReedM}{\mathrm{RM}}
\renewcommand{\epsilon}{\varepsilon}

\title{Expander Extraction and Local Testing of Interleaved Codes}

\author{%
\setlength{\tabcolsep}{18pt} %
\begin{tabular}{ccc}
    Noor Athamnah\thanks{School of Engineering and Applied Sciences, Harvard University, Cambridge, Massachusetts, USA. Supported in part by Simons Investigator Awards to Madhu Sudan (first, fourth and sixth authors) and Salil Vadhan (fourth author), a Jane Street Graduate Research Fellowship (fourth author), NSF Award CCF 2152413 (first and sixth authors) and AFOSR award FA9550-25-1-0112 (fourth and sixth authors). Email(s): \{\href{mailto:noor_athamnah@g.harvard.edu}{\textcolor{black}{\texttt{noor\_athamnah}}}, \href{mailto:aputterman@g.harvard.edu}{\textcolor{black}{\texttt{aputterman\}@g.harvard.edu}}} and \href{mailto:madhu@cs.harvard.edu}{\textcolor{black}{\texttt{madhu@cs.harvard.edu}}}.} 
    & 
    Prahladh Harsha\thanks{Tata Institute of Fundamental Research, Mumbai, India. Supported by the Dept. of Atomic Energy (RTI4014), and in part by Google Research Award. Email(s): \{\href{mailto:prahladh@tifr.res.in}{\textcolor{black}{\texttt{prahladh}}},\href{mailto:ashutosh.shankar@tifr.res.in}{\textcolor{black}{\texttt{ashutosh.shankar\}@tifr.res.in}}}.}
    &
    Sanjeev Khanna\thanks{Courant Institute School of Mathematics, Computing, and Data Science, New York University, New York, USA. Supported in part by NSF award CCF-2625203 and AFOSR award FA9550-25-1-0107. Email: \href{mailto:sanjeev.khanna@nyu.edu}{\textcolor{black}{\texttt{sanjeev.khanna@nyu.edu}}}.}
    \\[0.75em]
    Aaron Putterman\samethanks[1]
    &
    Ashutosh Shankar\samethanks[2]
    &
    Madhu Sudan\samethanks[1]
\end{tabular}
}

\maketitle
\def\shortabstract{1}
\begin{abstract} 
We show that the ``interleaving'' of every ``robustly locally testable'' code of high distance is robustly locally testable assuming the testing graph is sufficiently expanding. A code is said to be robustly locally testable if the code is given by a collection of local codes and every codeword when restricted to local views is a codeword of the associated local code, and furthermore for every word its distance from the code is approximated, to within a small additive error, by the average distance of the local views from the local codes. For integer $r$, the $r$-interleaving of a code over alphabet $\Sigma$ has as codewords all words over $\Sigma^r$ obtained by taking $r$ arbitrary codewords of the original code and creating a word of the same length by bundling the letters in every coordinate into a symbol over the larger alphabet. Our main result shows that robustness of tests is qualitatively preserved (with quantitative aspects being independent of $r$) for $r$-wise interleaved codes.

A central ingredient in our analysis is an ``expander extraction'' theorem, potentially of broader interest in the arena of ``expander decomposition''. Specifically we show that every (adversarially selected) $\Omega(1)$-dense subgraph of an excellent expander contains a modestly expanding subgraph on $\Omega(1)$ fraction of the vertices.
 When applied to the setting where the ``excellent expander'' is the complete graph, our result implies that every graph of constant density contains an expander on a constant fraction of the vertices. Even this special case, let alone the more general result, does not seem to have been noticed before. 
Our testing theorem makes blackbox use of the expander extraction theorem via yet another new notion in testing that we introduce called ``oblivious soundness''
which may be of additional technical interest.

\end{abstract}
\thispagestyle{empty}

\newpage

\tableofcontents
\thispagestyle{empty}

\newpage

\pagenumbering{arabic}

\section{Introduction}
This paper studies the ``robust local testability'' of ``interleaved codes'' and gives a general theorem about preserving local testability in interleaved codes. Along the way it proves a general theorem on the existence of large vertex induced expanders in dense subgraphs of highly expanding graphs. We describe the two parts in order below. (A reader interested in only the latter result may jump ahead to \cref{ssec:intro-expander}.)

\subsection{Robust Local Testability and Interleaved Codes}

An error-correcting code $C$ of length $n$ over alphabet $\Sigma$ is a subset of $\Sigma^n$, or equivalently a subset of $\{f:L \to \Sigma\}$ for some set $L$ of size $n$. The notion of a local test of a code has been studied since the 90s~\cite{BabaiFLS1991,RubinfeldS1996,GoldreichS2006}. 
An $\ell$-local test $T$ is given by a collection $R$ of constraints where a constraint $v\in R$ is given by a set $S_v \subseteq L$ with $|S_v| = \ell$ and a local code $C_v \subseteq \{g\colon S_v \to \Sigma\}$.  We say $T$ characterizes $C$ if (1) for every $f \in C$ and $v \in [m]$, we have $f|_{S_v} \in C_v$, and conversely (2) if $f\colon L \to \Sigma$ satisfies $f|_{S_v}\in C_v$ for all $v$ then $f \in C$. We say $T$ is an $\alpha$-local test for $C$ if we have the stronger property (2') for every $f\notin C$ we have $\Pr_{v \in R} [ f|_{S_v} \not\in C_v] \geq \alpha\cdot \delta(f,C)$, where $g|_T$ denotes the restriction of a function $g$ to a subset $T$ of the domain,  $\delta(f,g) := \frac{1}{|L|}\cdot |\{u \in L \mid f(u)\ne g(u)\}|$ denotes the relative Hamming distance between $f$ and $g$ and $\delta(f,C) := \min_{g \in C}\{\delta(f,g)\}$. 

\paragraph{Robust Local Testability:} Robust local testability is a strong notion of local testability, introduced in \cite{BenSassonGHSV2006,BenSassonS2006}, designed  to preserve local testability under code concatenation. A test $T$ characterizing a code $C$ is said to be $\epsilon_0$-strongly robust if for every $f\colon L \to \Sigma$ we have $\delta(f,C) \leq \E_{v \sim R} [\delta(f|_{S_v},C_v)] + \epsilon_0$.\footnote{Note that for a function $f$ that is randomly chosen to be at distance $\epsilon$ from some $g \in C$ we have $\E_{v \sim R} [\delta(f|_{S_v},C_v)] \leq \epsilon$ and so up to the additive error of $\epsilon_0$ this is the best possible relationship one could hope for.} In other words a strongly robust local test allows us to estimate, up to a tiny additive error, the global distance of a word from a code, by averaging local distances. 
Robust local testability of codes plays a fundamental role in the constructions of PCPs. Indeed, they epitomize the local-global connection that lies at the heart of PCP constructions. Robust local testability is also a rare phenomenon and relatively few codes have been shown to have robust local tests of non-trivial locality. The prime example here is the Reed-Muller code consisting of the evaluations of degree $d$ $m$-variate polynomials over some field $\F_q$. The local testability of these codes is often studied under the label ``low-degree testing''~\cite{RubinfeldS1996,AroraLMSS1998,RazS1997,AroraS2003,HarshaKSS2024}. The state of the art results here give a $q$-query $(d/q)^{\Omega(1)}$-strongly robust test for this family of codes, using a fairly involved algebraic proof~\cite{HarshaKSS2024}. Earlier results gave a $q^2$-query $(d/q)^{\Omega(1)}$-strongly robust test for the same family using a more combinatorial though still geometric argument~\cite{RazS1997}. 

Apart from this one example strong robust local testability of codes is not a well understood concept. It is not known what properties are necessary or sufficient for strongly robust testability; and further it is not known what operations preserve this feature. This work addresses the latter question by giving one operation that does preserve this property. 
Specifically, in this work we show how the ``interleaving'' of any robust test gets, as a blackbox, a robust local test, provided the test satisfies some natural distance and expansion conditions. We introduce the notion of interleaving below and discuss the connection to distance and expansion later.

\paragraph{Interleaved Codes:} Interleaving of codes is a basic operation that creates a code over a large alphabet from a code over a smaller alphabet by ``interleaving'' unrelated codewords together, where the interleaving of $r$-strings $w_1,\ldots,w_r \colon L \to\Sigma$ is simply the direct product of the strings, i.e., the function $W\colon L \to \Sigma^r$ with $W(i) = (w_1(i),\ldots,w_r(i))$.
Interleaving of codes\footnote{We remark that interleaving of codes have appeared in the literature under several alternate names: vector versions \cite{Paradise2021}, bundled codes \cite{BenSassonGHSV2006}, and high-dimensional codes.} arises naturally in various operations on codes including concatenation and tensor product (see \cite{GopalanGR2011} and references therein). They also arise, as in the works of \cite{DinurGKS2008,MinzerZ2025}, when extending families of codes over some field or group to an extension or product of the group. 

Interleaved codes often tend to preserve properties of the base code. This is easily seen for rate and distance which are preserved exactly. Interleaving also preserves unique decoding naturally. When decoding is extended to the setting of list-decoding then decoding interleaved codes is highly non-trivial and tackled in the elegant work of Gopalan, Guruswami, and Raghavendra~\cite{GopalanGR2011}. 
Local testability of interleaved Reed-Muller codes has also been considered before in the work of Paradise~\cite{Paradise2021}.
Note  that if $C$ is a local code with test $T$, then the $r$-interleaved code $C^{(r)}$ has the natural test $T^{(r)}$ which queries the same locations as $T$ and accepts if all coordinates accept. (Thus in this case both $C^{(r)}$ and the local codes $C^{(r)}_v$ are viewed as codes over $\Sigma^r$.)
Paradise~\cite{Paradise2021} shows that the lifting of an $\alpha$-local test for Reed-Muller codes leads to an $O(\alpha)$-local test for the $r$-interleaving of the code for all $r$. While the work only considers the testing of Reed-Muller codes, the methods generalize to other codes of sufficiently large distance. 

In this work we consider a new aspect, namely the robust local testability of interleaved codes. While we raise the question explicitly for the first time, it has been raised implicitly in previous works. In particular the work of Ben-Sasson, Goldreich, Harsha, Sudan and Vadhan~\cite{BenSassonGHSV2006} (see also Harsha~\cite{Harsha2004} (see also \cite[Theorem 9.13]{HarshaS2010})) uses the testability of interleaved Reed-Muller (aka multivariate polynomial) codes in order to construct length efficient PCPs. And a recent work of Minzer and Zheng~\cite{MinzerZ2025} effectively considers the $r$-interleaving of Reed-Muller codes.\footnote{\cite{MinzerZ2025} does not explicitly mention the notion of interleaving. Their codewords are degree $\leq d$ polynomials over $\F_q$ with coefficients from $\F_{q^r}$. This is easily seen to be equivalent to the $r$ interleaving of the family of degree $\leq d$ polynomials over $\F_q$ (with coefficients from $\F_q$).} In both works there is a natural way to extend the local tests of the base code to the interleaved code, but the analysis has to be done from scratch. In particular \cite{MinzerZ2025} roughly reproduce the analysis of Harsha, Kumar, Saptharishi and Sudan~\cite{HarshaKSS2024} for the base codes and notice that much of the analysis goes through without changes. 

Our work is motivated by the question: Can one simply lift the robust testability analysis of codes to their interleaved versions in a black-box fashion, possibly abstracting some explicit properties of the code? We note that the analysis from \cite{Paradise2021} works only in the ``unique'' decoding regime whereas an $\epsilon_0$-strong robust testing result for $\epsilon_0 < 1/2$ needs to work with list-decoding and this makes the task significantly more challenging. 

Nevertheless, we obtain a surprisingly clean and positive answer to this question, which takes an interesting detour through graph theory, due to the graph underlying the robust test - namely the bipartite graph on $L \cup R$ detailing the incidence of coordinates of the code (i.e., the set $L$) with the constraints (i.e., the set $R$). The expansion of this graph, along with the distance of the underlying codes, have always been considered important ingredients in the analysis of local tests. We show that sufficiently good expansion of this graph along with sufficiently high ``local distance'' of the underlying code are sufficient conditions to preserve robust local testability under interleaving. 

Local distance here refers to the quantity $\delta_\local := \min_v\{\delta(C_v)\}$, i.e., the minimum of the relative distances of the the local codes $C_v$ in the constraint. Local distance, along with expansion, lower bounds the global distance of the code (see \cref{lem:distance of global code}). Once again local distance is a natural parameter to focus on for robust analysis of local tests.

\begin{theorem}\label{thm:intro-robust}
    $\forall \epsilon_0'>0$ there exist $\epsilon_0, \beta,\lambda > 0$ such that for every code $C$ %
    with an $\epsilon_0$-strongly robust test $T$ with local distance at least $1-\beta$ and the underlying graph being a spectral expander of normalized second eigenvalue at most $\lambda$ we have that for every $r$, $T^r$ is an $\epsilon_0'$-strongly robust test for $C^r$.  
\end{theorem}

\cref{thm:intro-robust} is formalized more precisely in \cref{sec:LocalTestingofInterleaved} as \cref{thm:main-ltc}. The crucial aspect of the theorem above is that $\epsilon_0'$ does not depend on $r$. Furthermore the dependence between $\epsilon_0'$ and the other parameters is only a polynomial one. (For readers familiar with the Johnson bound, such polynomial dependencies are natural.) Results of this form are natural and indeed one of the virtues of the known testing results for Reed-Muller codes is that it gives, for every $\epsilon_0>0$, parameters $\beta_0,\lambda_0>0$, such that there are infinitely many codes of distance at least $1-\beta_0$ and tests with underlying graph having eigenvalue at most $\lambda_0$ and the test is $\epsilon_0$-strongly robust for every such code. Our result preserves this exact behavior also for every interleaving of the code, i.e., for every $\epsilon'_0>0$, and  $\beta_0,\lambda_0>0$, there are infinitely many codes $C$ of distance at least $1-\beta_0$ and tests $T$ with underlying graph having eigenvalue at most $\lambda_0$ such that for every $r$, the test $T^{(r)}$ is $\epsilon'_0$-strongly robust for the code $C^{(r)}$. 

As noted earlier, 
robust testing of interleaved codes has been studied in specific cases before. Some works~\cite{BenSassonGHSV2006,Harsha2004,HarshaS2010} observe that proofs of robust testing for a base code carry over directly to its interleaved counterpart, while others~\cite{MinzerZ2025} need to re-prove the result in the interleaved setting. In contrast \cref{thm:intro-robust} uses the testability of the base code in a blackbox manner. An immediate corollary of \cref{thm:intro-robust} is the following robust testability result of the line-point test for Reed-Muller (RM) codes, first proved by \cite{MinzerZ2025} by reproving the results of \cite{HarshaKSS2024} for interleaved codes.
\begin{corollary}[interleaved line-point test]
Let $\text{RM}_{m,d,\F}$ be the Reed-Muller code on the field $\F$ with dimension $m$ and degree $d$ and $T$ refer to the robust test given by choosing a random line in $\F^m$ and accepting if the restriction is a univariate polynomial of degree $d$. 

There exists a constant $\tau \in(0, 1]$ such that for every
finite field $\F$, $\eps_0 \in (0, 1)$, dimension parameter $m\geq 2$, and degree parameter $d$ satisfying  $\eps_0> (\nicefrac{d}{|\F|})^{\tau}$, the following holds.

For every positive integer $r$, $T^r$ is an $\eps_0$-strongly robust test for the $r$-interleaved code $\text{RM}_{m,d,\F}^r$.
\end{corollary}
This corollary follows from combining \cref{thm:intro-robust} with the facts that (1) the line-point test of \cite{HarshaKSS2024} is $\eps_0$-strongly robust for $\eps_0 = (\nicefrac{d}{|\F|})^\tau$ for a fixed constant $\tau \in (0,1)$, (2) the local code has distance $1-\nicefrac{d}{|\F|}$ and (3) the line-vs-point incidence graph has normalized second eigenvalue $\approx \nicefrac1{\sqrt{|\F|}}$.

A similar blackbox corollary follows for the interleaved plane-point test. Strong robust testability of the plane-point test was proved by Raz and Safra~\cite{RazS1997}, which was then extended to its derandomized version by Moshkovitz and Raz~\cite{MoshkovitzR2008}. The derandomized plane-point test $\Pi$ involves choosing a random plane by choosing a random point in $\F^m$ and two independent directions from $\mathbb{H}^m$ where $\mathbb{H}$ is a subfield of $\F$. The standard (or ``non-derandomized") case corresponds to the setting when $\mathbb{H}=\F$. \cref{thm:intro-robust} combined with the fact that the normalized second eigenvalue of the bipartite graph underlying the test $\Pi$ is $\approx 1/{|\mathbb{H}|}$ gives the below corollary.
\begin{corollary}[interleaved plane-point test]
There exist constants $\tau _1,\tau_2 \in(0, 1]$ such that for every
finite field $\F$, subfield $\mathbb{H}$ of $\F$, $\eps_0 \in (0, 1)$, dimension parameter $m\geq 3$, and degree parameter $d$ satisfying  $\eps_0> \max\{(\nicefrac{d}{|\F|})^{\tau_1}, (\nicefrac1{|\mathbb{H}|})^{\tau_2}$, the following holds.

For every positive integer $r$, $\Pi^r$ is an $\eps_0$-strongly robust test for the $r$-interleaved code $\text{RM}_{m,d,\F}^r$.
\end{corollary}

To the best of our knowledge, the only prior work to use the robust testability of the base code in (essentially) a blackbox manner is that of Paradise~\cite{Paradise2021}\footnote{We note that while the result is stated only for Reed-Muller codes, the proof is generic and depends only on coding-theoretic properties of the code and expansion of the underlying graph.}. Paradise's proof, however works only in the low-error setting, sometimes also referred to as the unique-decoding regime; in particular he shows that if the code is $\frac12$-robustly testable then the interleaved code is $\frac{1}{40}$-robustly testable. This falls short of strong robust testability.

While Paradise's proof also relies implicitly on the expansion properties of the underlying graph, our setting forces us to explore new notions in both local testing and in graph theory. In the former we introduce the notion of an ``oblivious" analysis of a test and show that tests can be made oblivious. In the latter direction we introduce a new (weak) notion of expansion called ``closure expansion'' and show how this notion connects to oblivious testing.
In doing so, our proof leads us to a novel question about expander graphs that is of independent interest. We turn to this question next and describe our results, before elaborating on the notions of {\em oblivious testing} and {\em closure expansion} in \cref{sec:tech}. 

\subsection{Expander Extraction}\label{ssec:intro-expander}

Suppose we start with a graph $G$ on $n$ vertices that is a good expander and an adversary deletes some $\epsilon$ fraction of the edges of $G$ to get a graph $\widehat{G}$, is $\widehat{G}$ still an expander? The answer is clearly no --- an $\Omega(\eps)$ fraction of vertices of $\widehat{G}$ may even be isolated. Nevertheless a short, say $o(1/\eps)$ length, random walk on $G$ starting at a random vertex would not even hit a missing edge and so most walks on $\widehat{G}$ do mix effectively, and so some effect of the expansion of $G$ survives.

Now suppose we alter the setting and now {\em most} edges of $G$, specifically $1-\eps$ fraction for some $\eps\to 0$, are {\em deleted} to get $\widehat{G}$. What aspects of the expansion of $G$ are still preserved? The theory of graph decomposition would suggest that one can decompose $\widehat{G}$ into a collection of expanders, with each component having conductance $\Omega(1/\log n)$ while preserving most of the edges of $\widehat{G}$ (see, for instance, \cite{SaranurakW2019}). 
But this is a relatively weak conclusion and does not use the fact that $\widehat{G}$ is a subsample, albeit adversarial, of a strong expander $G$.\footnote{This is also roughly the best possible without the assumption that $\widehat{G}$ is a subsample of a strong expander $G$: Consider for instance the cyclic graph $G_{n,d} = (\Z_n,E_{n,d})$ where $(i,j) \in E_{n,d} \Leftrightarrow i-j \in \{-d,\ldots,d\} \pmod{n}$. Here the largest expanding subgraphs have size $O(d)$ and not $\Omega(n)$.} 

Could it be the case that $\widehat{G}$ still contains an expander, as an induced subgraph, on $\Omega(n)$ vertices? Even when $G$ is the complete graph this question does not seem to have been asked/answered before, though known techniques suggest a positive answer. Since $\widehat{G}$ is a dense graph, notions such as graph regularity could come into play, while also more elementary tools that exploit the average degree being $\Omega(n)$ could be applied. But in settings where $G$ is already a somewhat sparse graph (as will be the case in our application) or even a constant degree graph, this question seems to have been completely unexplored. 

Here we give a surprisingly clean positive answer. Specifically we work with the notion of graph conductance (with a slight refinement, see \cref{def:conductance}) as a measure of expansion and show that if $G$ has conductance close to that of a random graph, then for every $\widehat{G}$ containing $\eps$ fraction of the edges of $G$ there is a set $B$ of size $\poly(\eps)\cdot n$ such that the induced subgraph of $\widehat{G}$ on $B$, which we denote $\widehat{G}[B]$, is a graph with positive conductance. (So the expansion is not as good as that of $G$, but still much better than could be obtained from graph decomposition on generic graphs.) We refer to this as an expander extraction theorem and state it informally below.

\begin{theorem}[Expander Extraction Theorem, Informal]\label{thm:intro-graph}
    $\forall \epsilon > 0$, $\exists \epsilon' > 0$ such that for every regular graph $G=(V,E)$ of sufficiently high conductance and for every subgraph $\widehat{G}$ containing $\epsilon$ fraction of the edges of $G$, there exists a vertex induced subgraph $\widehat{G}[B]$ of $\widehat{G}$ on a subset $B\subseteq V$ that contains at least $\epsilon'$ fraction of the edges of $G$ such that the conductance of $\widehat{G}[B]$ is a positive constant (depending only on $\epsilon$). Furthermore, $\epsilon'$ grows polynomially in $\eps$. 
\end{theorem}

See \cref{thm:graphExtraction} for a formal statement.

\subsection{Future directions}

This work shows that a basic operation, namely interleaving of codes, preserves robust local testability, albeit with a loss in parameters and with assumptions on the underlying graph. Along the way we also introduce and answer, to a first order, a question about the existence of expanding subgraphs in dense subgraphs of an expander graph. 

While our results address the main questions qualitatively, there is a lot of room for quantitative improvements. In the expander extraction theorem, we require a graph whose conductance is excellent (most edges leave small sets), in order to show that every dense subgraph contains a decent expander (one where every small set has a constant fraction of its edges leaving the set) on a linear fraction of the vertices. It would be qualitatively interesting to bridge the difference between the assumption and the conclusion. Is it necessary to assume excellent expansion? And if we do, could the conclusion also guarantee an excellent expander? On a more refined note every quantitative aspect including the size of the extracted expander may be improved. Counterexamples showing no improvements are possible would also be equally interesting.

Turning to interleaved codes, we showed that if the basic code is $\epsilon_0$-robust then the interleaved code is $\epsilon_0^{\Omega(1)}$-robust. We did not attempt to optimize the exponent but it is a small constant and it would be interesting to improve this. A plausible answer might only involve an additive difference depending on the distance of the code and possibly the expansion of the underlying graph. Indeed while both our proof and Paradise \cite{Paradise2021}'s proof (implicitly) use  the expansion properties of the underlying graph, it is unclear whether expansion is necessary at all. An interesting question is: Is it possible to bypass expansion entirely at least in the special case of linear codes? (Note that our work does not depend on the linearity of the underlying code.) Answering this question in either direction would be very interesting --- with an affirmative answer adding to the body of tools of use in testability, and a negative answer contributing to the limited pool of counterexamples in testing. 

In general we note that robust local testability is a relatively little understood phenomenon. Other than a few specific families of codes where it has been analyzed there are very few general results. Even more strikingly there are few counterexamples to natural questions. It would be very valuable to have a larger body of codes offering barriers to local testability.

\paragraph{Organization of the rest of the paper.} In \cref{sec:tech} we give an overview of our proofs of \cref{thm:intro-robust} and \cref{thm:intro-graph}. In \cref{sec:graph-results} we give a formal statement of our expander extraction theorem after introducing the necessary graph-theoretic preliminaries. We then prove the expander extraction theorem in \cref{sec:expansion-proof}. We then turn to the coding theoretic part of the paper and state our testing theorem for interleaved codes in \cref{sec:LocalTestingofInterleaved} after introducing the necessary definitions. We then prove our testing theorem in \cref{sec:code-proofs}.

\paragraph{AI Disclosure:} No AI tools were used at any stage of this work.

\section{Techniques and proof overviews} \label{sec:tech}

We start with some basic background on how local testing questions lead to some graph-theoretic ones.

\paragraph{Background:} Recall that the goal of robustness analysis of an $\ell$-local test $T = \{(S_v,C_v)\}_{v \in R}$ of a code $C \subseteq \{f\colon L \to \Sigma\}$ is to compare the quantities $\delta(f,C)$ and $\rej(f) := \E_{v \sim R}[\delta(f|_{S_v},C_v)]$, for every function $f\colon L \to \Sigma$. Since both $\delta(f,C)$ and $\rej(f)$ will be close to $1$, we will focus on the complementary quantities $\agr(f,C):=1 - \delta(f,C)$ and $\acc(f):=1-\rej(f)$. It is natural to now associate a bipartite graph $G = (L,R,E)$ with a local test $T$ where $(u,v) \in E$ if and only if $u \in S_v$. We call $G$ the graph underlying the test $T$. To understand $\rej(f)$ (or $\acc(f)$), we view $f$ as a labeling of the left vertex set $L$ and consider a labeling $f_{\local}\colon R \to \Sigma^{\ell}$ of the right vertices with $f_{\local}(v) \in C_v$ for every $v \in R$. Call an edge $(u,v)$ ``inconsistent'' if $f(u) \ne (f_{\local}(v))(u)$. It is straightforward to see that $\rej(f)$ is the minimum over all possible labelings $f_{\local}$ of the fraction of inconsistent edges. (Here we are using the fact that the right degrees are constant.) Much of the analysis in this paper focuses on the relationship between the labelings $(f,f_\local)$, and the subgraph formed by the (in)consistent edges in the testing graph.

\paragraph{Oblivious tests:} A robust-local testing theorem says that given labelings $(f,f_\local)$ such that an $\epsilon$ fraction of the edges of the underlying graph are consistent, there exists a subset of $S \subset L$ containing an $(\eps-\eps_0)$-fraction of the vertices of $L$ and a codeword $g \in C$ such that $f|_S = g|_S$. Let $\widehat{E}$ denote the set of consistent edges. A priori, the set $S$ shown to exist by the local testing theorem depends not only on the set $\widehat{E}$ but also on the actual labeling $(f,f_\local)$. We say a test is {\em obliviously robust} if the set $S$ is independent of the labeling and depends only on $\widehat{E}$ (see \cref{def:oblivious-test}). Non-obliviousness is a critical barrier to testing interleaved codes. Given interleaved labelings $F = (f_1,\ldots,f_r)$ and $F_\local = (f_{\local,1},\ldots,f_{\local,r})$ by applying the testing theorem coordinate wise to the pairs $(f_i,f_{\local,i})$ one may get large sets $S_i \subseteq L$ and codewords $g_i$ such that $f_i$ and $g_i$ agree on $S_i$. But now the interleaved function $F$ only agrees with the interleaved codeword $G = (g_1,\ldots,g_r)$ on $S := \cap_i S_i$ and this could be tiny or even empty. (We remark here that in the unique-decoding setting of Paradise, the sets $S_i$ are uniquely determined from $f_i$'s and this makes it easy to show that the interleaved tester essentially accepts only when sampling coordinates from $S=\cap_i S_i$. All this reasoning completely fails in the list-decoding regime.)  On the other hand, a sufficiently strong oblivious testing result (one that works relative to any large subset $\widehat{E}$ of the consistent edges) yield $S_i = S$ on each coordinate and thus would suffice for a testing result for the interleaved code. Indeed previous works demonstrating testability of specific interleaved codes show such an oblivious testing result in the special cases, by going through the proof carefully. A main contribution in this paper is to use some graph-theoretic arguments to derive oblivious testing as a consequence of robust testing as a black box using only assumptions about the distance of the underlying code and expansion of the underlying graph (see \cref{lemma:StrongToWeakOblivious}). 

\paragraph{Closure expansion:} To prove that robust tests are also oblivious we work with a weak notion of expansion called closure expansion. Given a graph $\widehat{G}=(\widehat{V},\widehat{E})$ a parameter $\gamma\in [0,1]$ and a set $S \subseteq V$ we say the $\gamma$-closure of $S$ is the smallest subset $\cl({S}) \subseteq \widehat{V}$ that contains $S$ such that every vertex outside $\cl({S})$ has fewer than $\gamma$-fraction of its neighbors in $\cl({S})$ (see \cref{def:closure}). We say a graph is a $(\gamma,\delta)$-closure expander if the $\gamma$-closure of every set of density at least $\delta$ is the entire vertex set. Closure expansion is a very weak notion of expansion (and does not even imply that a graph has logarithmic diameter). It is nevertheless some form of well-connectedness that is essentially implied by the notion of conductance expansion (see \cref{prop:conductanceToClosure}), In our context it is very useful in converting a non-oblivious testing result into an oblivious one as we explain below.

Let $\widehat{E}$ be a subset of the consistent edges containing $\epsilon$ fraction of the edges. Assume the graph $G = (L \cup R,\widehat{E})$ (viewed as a non-bipartite graph) is a $(\gamma,\delta)$-closure expander. (This assumption is unlikely to hold, but it suffices for the intuition.) Assume further that $|L|=|R|$. Suppose a given test is $\epsilon_0$-robust, then we get that there is a subset $S$ of $L$ containing $\epsilon-\epsilon_0$ fraction of the vertices of $L$, and thus $(\eps-\eps_0)/2$ fraction of all vertices where the labeling $(f,f_\local)$ is consistent with the labeling induced by a codeword $g \in C$. Now if the distance of the local codes $C_v$ is at least $1-\gamma$, it is a straightforward argument to show that the labeling of every vertex in the $\gamma$-closure of $S$ is also consistent with the labeling induced from $g$. Finally assuming $(\eps-\eps_0)/2\geq \delta$ we also get that the closure of $S$ is the entire vertex set $L \cup R$ and so the given labeling $(f,f_\local)$ equals the labeling induced from $G$ everywhere.

Of course the assumption that $G = (L \cup R,\widehat{E})$ is a closure expander is not realistic, given that $\widehat{E}$ is effectively adversarially chosen. An adversary can certainly leave many vertices isolated or choose to cut the graph in many small pieces while retaining $\epsilon$-fraction of the edges. This is where our expander extraction theorem (\cref{thm:intro-graph}) comes in handy --- it asserts that even though $G = (L \cup R,\widehat{E})$ is not a closure expander, there exists a subset $B \subseteq L \cup R$, such that the induced subgraph of $G$ on $B$ is a closure expander and has $\epsilon'$ fraction of edges. This allows us to carry out the argument of the previous paragraph (with some change in parameters) to conclude that the given labeling $f$ agrees with codeword $g$ on all of $B$.  And the key aspect here is that the final agreement set is $B$ which depended only on $\widehat{E}$ and not on $f$, which establishes that the test $T$ is oblivious. (We note that an additional step that is formally necessary is to argue that if we apply a robust local testing theorem with some set $E'$ of consistent edges, then the set of vertices where $f$ agrees with a codeword mostly comprises of vertices of positive degree in $S'$. This is proved formally in \cref{lem:weakTestToWeakSupported}.)

Putting the ingredients above together leads to a proof of \cref{thm:intro-robust}. See \cref{sec:LocalTestingofInterleaved} for further details.

\paragraph{Expander Extraction:} We finally make a few comments on the proof of the expander extraction theorem (\cref{thm:intro-graph}). 

A natural first approach towards proving any kind of expander extraction theorem is the idea to recursively remove edges participating in sparse cuts. More formally, in this setting we are given a graph $\widehat{G} = (V, \widehat{E})$, and one can define the sparsity of a cut $S$ to be $\frac{|\widehat{E}[S, V \setminus S]|}{\min(\mathrm{Vol}_{\widehat{G}}(S), \mathrm{Vol}_{\widehat{G}}(V \setminus S))}$, where $\mathrm{Vol}_{\widehat{G}}(S) = \sum_{v \in S} \mathrm{deg}_{\widehat{G}}(v)$.\footnote{We will often consider multiple graphs on the same vertex set and so we use the subscript in $\mathrm{Vol}_{\widehat G}(S)$ to explicitly specify the graph where the degrees are being counted to get the volume.} One way to find good conductance expanders inside an arbitrary graph $\widehat{G}$ is then to simply find the \emph{sparsest} cut $S \subseteq V$, and delete all edges participating in this cut, thereby separating the graph into two components. In fact, via a simple charging argument, one can show that in an arbitrary graph $\widehat{G} = (V, \widehat{E})$, this procedure will terminate and reveal a collection of induced subgraphs which are $\Omega( 1 / \log(n))$ conductance expanders (see, for instance, \cite{SaranurakW2019} for a more complete description of this procedure).  Unfortunately, this does not suffice for our purposes: first, in \cref{thm:intro-graph}, we require the conductance of the graph we discover to be a \emph{constant}, with no dependence on the number of vertices in the graph. Expander decompositions emanating from the above approach always return conductances which are $O(1 / \log(n))$. Second, \cref{thm:intro-graph} also requires that we find a \emph{single expander} of large size, namely containing a constant fraction of the edges in the starting graph. This too is not implied by known expander decompositions, which instead only seek to bound the number of edges crossing between the discovered expander components (and not argue that any single expander component is of large size).

Instead, our approach towards proving \cref{thm:intro-graph} takes inspiration from the above procedure and the definition of a closure expander. Recall that in the definition of a closure expander, there are two parameters: the first is a parameter $\delta$ which acts as a ``density threshold''; any subset of vertices of density $\geq \delta$ should have a closure which equals the entire graph, but for any subset of smaller density, we have no such constraint. The second parameter is $\gamma$ which controls how strict we are when deciding to include vertices in the closure (a higher $\gamma$ requires more edges). 

Inspired by this, rather than considering \emph{any} sparse cut when we perform our iterative sparse cut removal,  we only consider cuts  $(X, V \setminus X)$ in the graph for which (a) $\mathrm{Vol}(X) \geq \delta \cdot \mathrm{Vol}(V)$ (sufficient density) and (b) $|\widehat{E}[X, V \setminus X]| \leq \gamma \cdot \mathrm{Vol}(V \setminus X)$ ($\gamma$-sparsity).

To analyze this procedure and show that it makes non-trivial progress towards finding good, dense expanders, we explicitly track the density of the resulting subgraphs that are revealed after performing each sparse cut. We define $\rho$ to be the starting density of the graph $\widehat{G}$ \emph{in the original graph} $G$ (which by the assumption of \cref{thm:intro-graph} was equal to $\epsilon$), $\rho(X) = \frac{2\cdot |\widehat{E}[X]|}{\mathrm{Vol}_G(X)}$ to be the density of the resulting subgraph on $X$, $\rho(V \setminus X) = \frac{2\cdot |\widehat{E}[V \setminus X]|}{\mathrm{Vol}_G(V \setminus X)}$ to be the density of the resulting subgraph on $V \setminus X$. Via careful accounting, we can show that in each round of sparse cut removal, either:
\begin{enumerate}
    \item $\rho(X) \geq \rho$. In this case, the density on the resulting subgraph $X$ is in fact \emph{better} than our starting graph $\widehat{G}$. In this case, we continue recursively finding cuts in the subgraph $\widehat{G}[X]$.
    \item Otherwise, we show that $\rho(V \setminus X) \geq \rho - 2\gamma$. In this case, we continue recursively finding cuts in the subgraph $\widehat{G}[V \setminus X]$. Importantly, although we have lost density in our subgraph (it has decreased by $2\gamma$), the key observation is that we will never be in this case too many times. Indeed, we imposed the condition that $\mathrm{Vol}(X) \geq \delta \cdot \mathrm{Vol}(V)$, which means that $\mathrm{Vol}(V \setminus X) \leq \mathrm{Vol}(V) -\delta \cdot \mathrm{Vol}(V) $; such a decrease in the volume can only happen $1/\delta$ times!
\end{enumerate}

All together, the above can be used to show that for any graph $G = (V, E)$ with $m$ edges and $n$ vertices, and $\widehat{G} = (V, \widehat{E})$ which is a subgraph of $G$ with $\eps m$ edges, for any choice of $\gamma > 0, \delta > 0$ such that $\gamma \leq \eps \delta / 4$, there is a set of vertices $S \subseteq V$ such that:
\begin{enumerate}
    \item There are no $\gamma$-sparse cuts on sets of density $\geq \delta$; For every set $T \subseteq S$ with $\mathrm{Vol}_G(T) \geq  \delta \cdot \mathrm{Vol}_G(V)$, it is the case that \[
    |E_{\widehat{G}[S]}[T, S - T]| \geq \gamma \cdot \mathrm{Vol}_G(S - T)
    .\]
    \item The density of $S$ is still high; $\frac{2|\widehat{E}[S]|}{\mathrm{Vol}_G(S)} \geq \eps / 2$.
\end{enumerate}

There is still one final hurdle: this characterization can be trivial if $\mathrm{Vol}_G(S) \leq \delta \cdot \mathrm{Vol}_G(V)$. In this case, it will then be true that for every set $T \subseteq S$, $\mathrm{Vol}_G(T) <  \delta \cdot \mathrm{Vol}_G(V)$, and so the first condition holds vacuously, and there is no guarantee of any expansion-like behavior. This is where the final key ingredient comes in. In \cref{thm:intro-graph}, we explicitly made an assumption that the graph $G$ was a \emph{good expander}, and so far, this fact has not yet been used. It turns out however, that $G$ being a good conductance expander can be used in conjunction with the second condition above to show that $\mathrm{Vol}_G(S)$ must be large! The reason for this is intuitive: in any expander, it should not be possible to find any small set of vertices which contains disproportionately many edges (the edges in general should be ``spread out''). So, for any set of vertices $S$ where $\frac{2|\widehat{E}[S]|}{\mathrm{Vol}_G(S)} \geq \eps / 2$, it should be the case that $S$ is proportionately large in $V$, and this turns out to indeed be the case. With this in hand, the first condition above becomes non-trivial, and we obtain our strengthened expander decomposition statement of \cref{thm:intro-graph}.

\section{Expander Extraction: Definitions and Main Result(s)} \label{sec:graph-results} 

In this section we first review the two standard definitions of expansion, spectral and conductance, and then state our main theorem formally as \cref{thm:graphExtraction}. We note that we use a slight variant of the usual definition of conductance (see \cref{def:conductance}) which requires small sets to expand more than large sets --- this makes this definition more consistent with the notion of spectral expansion and is used in \cref{lem:spectralToConductance} to give a tighter bound on the relation between spectral and conductance expansions.
In the second part of this section we define ``Closure expansion'' and show that closure expansion is implied by conductance expansion. Finally we state a corollary of \cref{thm:graphExtraction} in terms of closure which we will use in \cref{sec:LocalTestingofInterleaved}.

\subsection{Preliminaries}\label{ssec:expanderPrelims}

\paragraph{Notation:}
For a graph $G = (V, E)$, and a subset $S \subseteq V $ of vertices, we let $E[S] = E \cap (S \times S)$ denote all edges with both endpoints in $S$. For sets $S, T \subseteq V$, we use $E[S, T] = E \cap (S \times T)$ to denote all edges with one endpoint in $S$ and the other in $T$.

Occasionally, we will work with subgraphs $\widehat{G} = (\widehat{V}, \widehat{E})$, with $\widehat{V} \subseteq V$, $\widehat{E} \subseteq E$. We use $E_{\widehat{G}}$ and $\widehat{E}$ interchangeably to refer to the edge set defined by this subgraph.

We use $\mathrm{Vol}_G(S)$ to denote the sum of degrees of vertices in $S$, i.e., $\mathrm{Vol}_G(S) = \sum_{v \in S} \mathrm{deg}_G(v)$.

\paragraph{Definitions:} We now revisit some standard definitions of expansion associated with (bipartite) graphs, and recall/prove some basic properties. We start by recalling the spectral notion of expansion and the well known expander mixing lemma.

\begin{definition}[Bipartite Spectral Expansion] \label{def:bipartite-expander}
    For $x \in \R^n$, let  $\|x\|=\sqrt{\frac{1}{n}{\sum_i x_i^2}}$ denote its expectation norm.
    Let $G=(L, R,E)$ be a bipartite biregular graph, and let $M\in{\mathbb{R}^{L\times R}}$ be the adjacency matrix normalized such that $\|M\mathbf{1}\|=1$. 
    For $\lambda > 0$, we say that $G$ is a $\lambda$-spectral expander if  
    \[\max_{v\perp \mathbf{1}}\left\{\frac{\|Mv\|}{\|v\|}\right\}\leq \lambda.\]

\end{definition}

\begin{lemma}[Expander Mixing Lemma, see Lemma 2.8 in \cite{DinurK2017}]\label{lem:EML}
    Let $G = (L, R, E)$ be a biregular, bipartite $\lambda$-spectral expander. Then, for every $S \subseteq L, T \subseteq R$ with $|S| = \alpha |L|$, $|T| = \beta |R|$,
    \[
    \left | \frac{\left|E[S,T]\right|}{|E|} - \alpha \beta \right | \leq \lambda\sqrt{\alpha \beta (1- \alpha) (1 - \beta)}.
    \]
\end{lemma}

The central notion of interest to us is conductance which we define next with two refinements. First, we alter the definition slightly to force small sets to expand more than large sets --- this leads to a definition closer in spirit to the conclusion of the expander mixing lemma. A more technical difference, which will be useful in our proofs, is to measure expansion (and in particular volume of sets of vertices) in a graph $\widehat{G}$ in terms of a base graph $G$ that contains $\widehat{G}$. Note that such analysis methods have been used in the more classic study of expander decomposition as a way to ensure that vertex degrees remain high (see, for instance, \cite{SaranurakW2019}). To our knowledge, we are the first to employ this method to prove \emph{global properties} of the resulting expanders we discover. 

%\vspace{2cm} Not sure why this was there so I commented it out - please reinstate if there was a reason. - Ashutosh

\begin{definition}\label{def:conductance}
    Let $G = (V, E)$ be a graph and let $\widehat{G} = (\widehat{V}, \widehat{E})$ be an arbitrary subgraph. For a set $S \subseteq \widehat{V}$,
    we say that the ambient conductance of the cut $S$ in $\widehat{G}$ relative to $G$ is
    \[
    \phi_{\widehat{G}, G}(S) = \frac{2 \cdot |E| \cdot |\widehat E[S, \widehat{V} - S]| }{\mathrm{Vol}_{G}(S) \cdot \mathrm{Vol}_{G}(\widehat{V} - S)}.
    \]
    The ambient conductance of the graph $\widehat{G}$ relative to $G$ is defined as 
    \[
   \phi(\widehat{G},G) = \min_{\emptyset \subset S \subset \widehat{V}} \phi_{\widehat{G},G}(S).\footnote{The normalization from the previous equation is chosen so that for every graph $G$ on $n$ vertices, its ambient conductance relative to itself is $\phi(G)\leq 1 + \frac1{n-1} = 1+o_n(1)$. (In particular the cut with the minimum degree vertex on one side and all other vertices on the other witnesses this upper bound.) The clique on $n$ vertices matches this bound, and expanding graphs achieve $\phi \to 1$.}
    \]
    We say that $\widehat G$ is a $\phi$ ambient conductance expander with respect to $G$ if $\phi(\widehat{G},G)\geq \phi$.
    Finally we define the ambient conductance of a graph $G$, denoted $\phi(G)$, to be its ambient conductance relative to itself, i.e., $\phi(G) = \phi(G,G)$. 
\end{definition}

Note that if $\widehat{G}$ has ambient conductance $\phi$ with respect to $G \supseteq \widehat{G}$ then it also has ambient conductance at least $\frac{|\widehat{E}|}{|E|}\cdot \phi$ (with respect to itself). 
We will be particularly interested in graphs $G$ where $\phi(G)$ approaches $1$. A priori, it is not necessarily clear that such graphs even exist, except for simple examples like the complete graphs. But as we show next, good \emph{spectral} expanders do have this property. (Note that because our underlying graphs will be bipartite, we will state this expansion condition only for bipartite graphs, though naturally they can be amended to hold for non-bipartite graphs as well.)

\begin{lemma}\label{lem:spectralToConductance}
    For every $\phi < 1$ there exists $\lambda > 0$ such that if a bi-regular bipartite graph $G$ is a $\lambda$-spectral expander then $G$  has ambient conductance at least $\phi$. Specifically the lemma holds for $\lambda = 1-\phi$. 
\end{lemma}

\begin{remark} The bound above may be contrasted with (the easy direction of) Cheeger's inequality which also relates spectral expansion with a notion of ambient conductance. We make two remarks in this context.
\begin{enumerate}
    \item The bound $\lambda = 1-\phi$ above is stronger than the one guaranteed by Cheeger's inequality, which would require $\lambda \leq 1 - 2\phi$ (and thus only ensures $\phi \to \frac12$ as $\lambda$ goes to $0$). This improvement is due to the refined definition of ambient conductance that we use in \cref{def:conductance}.
    \item In addition to the difference in the notion of ambient conductance, our proof here relates a bipartite spectral condition to a general ambient conductance condition  (not necessarily one designed for bipartite graphs) on graphs, adding a few more lines of calculations to the proof below.
\end{enumerate}
\end{remark}

\begin{proof}
     Let $G = (L, R, E)$ be a bipartite graph which is a $\lambda$-spectral expander, and consider any cut $S \subseteq L \cup R$. Then, we see that 
     \[
     |E[S, \overline{S}]| = |E[S\cap L, \overline{S} \cap R]| + |E[\overline{S}\cap L, S \cap R]|.
     \]
     Setting $\alpha = |S\cap L|/|L|$ and  $\beta = |S\cap R|/|R|$ and applying \cref{lem:EML}, we get
     \[
     |E[S, \overline{S}]| \geq |E| \cdot (\alpha (1 - \beta) + \beta (1 - \alpha)) - 2 |E| \lambda \cdot \sqrt{\alpha \beta (1 - \alpha) (1 - \beta)}
     \]
     \begin{align}
     = |E| \cdot (\alpha (1 - \beta) + \beta (1 - \alpha)) \cdot \left (1 - 2 \lambda \frac{\sqrt{\alpha \beta (1 - \alpha) (1 - \beta)}}{\alpha (1 - \beta) + \beta (1 - \alpha)} \right ).  \label{eq:phi-num}  
     \end{align}

Now, we see that 
\[
\mathrm{Vol}_G(S) = \mathrm{Vol}_G(S \cap L) + \mathrm{Vol}_G(S \cap R) = \alpha \cdot \mathrm{Vol}_G(L) + \beta \cdot \mathrm{Vol}_G(R) = (\alpha + \beta) \cdot |E|,
\]
where the last line uses the fact that $\mathrm{Vol}_G(L) = |E| = \mathrm{Vol}_G(R)$ because $G$ is bipartite.
Likewise,
\[
\mathrm{Vol}_G(\overline{S}) = 2 \cdot |E| - \mathrm{Vol}_G(S) = (2 -\alpha - \beta) \cdot |E|.
\]
Putting the two together we get 
\begin{align}
\mathrm{Vol}_G(S)\cdot \mathrm{Vol}_G(\overline{S}) = (\alpha + \beta) \cdot (2 - \alpha - \beta) \cdot |E|^2 \leq 
2(\alpha(1-\beta)+\beta(1-\alpha))\cdot |E|^2,  \label{eq:phi-denom} 
\end{align}
where the final inequality follows from $\alpha \beta \leq (\alpha+\beta)^2/4$. 
Plugging \cref{eq:phi-num} and \cref{eq:phi-denom} into the definition of ambient conductance (see \cref{def:conductance}), we see that 
\begin{align*}
     \phi_{G, G}(S) 
     & \geq \frac{2 \cdot |E| \cdot |E| \cdot (\alpha (1 - \beta) + \beta (1 - \alpha)) \cdot \left (1 - 2 \lambda \frac{\sqrt{\alpha \beta (1 - \alpha) (1 - \beta)}}{\alpha (1 - \beta) + \beta (1 - \alpha)} \right )}{2(\alpha(1-\beta)+\beta(1-\alpha))\cdot |E|^2}  \\
     & = 1 - 2 \lambda \frac{\sqrt{\alpha \beta (1 - \alpha) (1 - \beta)}}{\alpha (1 - \beta) + \beta (1 - \alpha)}  \\
     & = 1 - 2 \lambda f(\alpha(1-\beta),\beta(1-\alpha)) \\
     & \geq 1 - \lambda,  
\end{align*}
where the third line above uses the definition $f(x,y) := \frac{\sqrt{xy}}{x+y}$ and final inequality uses $f(x,y) \leq 1/2$ for all $x,y$ which follows from the AM-GM inequality.
In particular, setting $\lambda = 1 - \phi$ yields our desired lemma.
\end{proof}

\begin{restatable}[Expander Extraction]{theorem}{GraphExtRestate}\label{thm:graphExtraction}
$\forall \epsilon > 0$, $\exists \phi <1, \phi'>0, \epsilon' > 0$ such that the following holds: 
For every $G = (V,E)$ with ambient conductance at least $\phi$ and for every subset $\widehat{E} \subseteq E$ satisfying $|\widehat{E}| \geq \eps\cdot |E|$ there exists a
subset $B \subseteq V$ satisfying $|\widehat{E}[B]| \geq \epsilon' |E|$ such that $\widehat{G}[B] := (B,\widehat{E}[B])$ has ambient conductance at least $\phi'$ with respect to $G$.
Specifically the theorem holds for  $\phi =  1-\eps/100$, $\phi' = \frac{\eps^2}{32}$ and $\epsilon' = \frac{\eps^2}{16}$, and thus yields that $\phi(\hat{G}[B]) \geq \frac{\eps^4}{512}$.
\end{restatable}

We prove \cref{thm:graphExtraction} in \cref{sec:expansion-proof}. 

\subsection{Closure Expanders}

The ultimate object of interest to this paper is a much weaker notion of expanders that we call \emph{closure expanders}. These are graphs where every sufficiently large set ``grows'' to the whole graph, where the growth process adds to the current set every vertex that has sufficiently many neighbors among the current set. (We define this formally below.) It turns out that this closure process is not only what we seek for the task of testing interleaved codes, it also provides insights into the proof of the Expander Extraction theorem (\Cref{thm:graphExtraction}). 

To start, we introduce the notion of the $\gamma$-closure of a set of vertices. The following definitions will also use the notion of expansion of a graph $\widehat{G}$ relative to some parent graph $G$. 

\begin{definition}\label{def:closure}
    Let $G = (V, E)$ be a graph, let $\gamma > 0$, and let $\widehat{G}=(B,\widehat{E})$ be a subgraph of $G$. Let $S \subseteq B$ be a subset of the vertices. The \emph{$\gamma$-closure} of $S$ in $\widehat{G}$ with respect to $G$ is the result of iteratively adding any vertex $v \in B$ for which $\widehat E[v, S] \geq \gamma \cdot \mathrm{deg}_{G}(v)$. Equivalently, the $\gamma$-closure of $S$ is the minimal set $\cl({S}) \subseteq B$ satisfying $S \subseteq \cl({S})$  and $\widehat E[v, \cl({S})] < \gamma \cdot \mathrm{deg}_{G}(v)$ for every $v \in B \setminus \cl({S})$.
\end{definition}

Next, we define the notion of a $(\gamma, \delta)$-closure expander:

\begin{definition}\label{def:closureExpander}
     Let $G = (V, E)$ be a graph, let $\gamma > 0$, and $\widehat{G}=(V,\widehat{E})$ a subgraph of $G$. For $\delta > 0$, and a set of vertices $B \subseteq V$ we say that the graph $\widehat{G}[B]$ is a \emph{$(\gamma, \delta)$ closure expander} with respect to $G$ if for every subset $S \subseteq B$ with $\mathrm{Vol}_{G}(S) \geq \delta \cdot \mathrm{Vol}_G(V)$, it is the case that the $\gamma$-closure of $S$ (in $\widehat{G}[B]$ with respect to $G$) equals $B$. We say $G = (V, E)$ is a $(\gamma, \delta)$ closure expander if it is a $(\gamma, \delta)$ closure expander with respect to itself.
\end{definition}

The following proposition is essentially immediate.

\begin{proposition}\label{prop:conductanceToClosure}
    Let $G = (V, E)$ be a graph and let $\widehat{G} = (B, \widehat{E})$ be an arbitrary subgraph. Suppose that $\widehat{G}$ is a $\phi'$ ambient conductance expander with respect to $G$. Then, for every $\delta > 0$, $\widehat{G}$ is a $(\phi' \cdot \delta, \delta)$-closure expander with respect to $G$.
\end{proposition}

\begin{proof}
    Indeed, consider any set $S \subseteq B$ such that $\mathrm{Vol}_G(S) \geq \delta \cdot \mathrm{Vol}_G(V)$. Because $\widehat{G}$ is a $\phi'$ ambient conductance expander with respect to $G$, we know that 
    \[
    |\widehat E[S, B-S]| \geq \frac{\phi' \cdot \mathrm{Vol}_G(S) \cdot\mathrm{Vol}_G(B- S) }{2 |E|}.
    \]
    Using the fact that $\mathrm{Vol}_G(S) \geq \delta \cdot \mathrm{Vol}_G(V)$, we see that 
        \[
    |\widehat E[S, B-S]| \geq \phi' \cdot \delta \cdot\mathrm{Vol}_G(B-S).
    \]
    We can re-write the above as 
    \[
    \sum_{v \in B-S}|\widehat E[S, v]| \geq \phi' \cdot \delta \cdot\sum_{v \in B-S } \mathrm{deg}_G(v).
    \]
    In particular, this implies that there must then \emph{exist} a vertex $v \in B-S$ such that $|E_{\widehat{G}}[S, v]| \geq\phi' \cdot \delta \cdot  \mathrm{deg}_G(v)$. This vertex $v$ is then added to the set $S$ as in \cref{def:closure}. Thus, the set $S$ will continue to grow until $S = B$, and so $\widehat{G}$ is a closure-expander with parameters $(\phi' \cdot \delta, \delta)$ as per \cref{def:closureExpander}.
\end{proof}

Combining \cref{lem:spectralToConductance} and \cref{prop:conductanceToClosure} with \cref{thm:graphExtraction} immediately yields the following corollary which we use in the proof of \cref{thm:main-ltc}.

\begin{corollary}\label{cor:ClosureExpanderExtraction}
    $\forall \epsilon > 0$, $\exists \lambda>0, \phi'>0, \epsilon' > 0$ such $\forall \delta>0$ that the following holds: 
For every bipartite graph $G = (L,R,E)$ that is a $\lambda$-spectral expander and for every subset $\widehat{E} \subseteq E$ containing at least an $\epsilon$ fraction of the edges, then there exists a
subset $B \subseteq L \cup R$ satisfying $|\widehat{E}[B]| \geq \epsilon' |E|$ such that $\widehat{G}[B] := (B,\widehat{E}[B])$ is a $(\delta\cdot \phi',\delta)$-closure expander with respect to $G$.
Specifically the corollary holds for  $\lambda =  \epsilon/100$, $\phi' = \frac{\epsilon^2}{32}$ and $\epsilon' = \frac{\epsilon^2}{16}$.
\end{corollary}

\begin{proof}
    By \cref{lem:spectralToConductance} we have that $G$ has ambient conductance at least $\phi = 1 - \lambda$. Now applying \cref{thm:graphExtraction} we get that there is a subset $B \subseteq L \cup R$ satisfying $|\widehat{E}[B]| \geq \epsilon' |E|$ such that $\widehat{G}[B] := (B,\widehat{E}[B])$ has ambient conductance at least $\phi'$. Now applying \cref{prop:conductanceToClosure} we get that $\widehat{G}[B]$ is a $(\delta\cdot \phi',\delta)$-closure expander with respect to $G$ for every $\delta > 0$. 
\end{proof}

\section{Expander Extraction: Proofs} \label{sec:expansion-proof}

In this section, we prove \Cref{thm:graphExtraction}. Specifically we show that if we are given an excellent expander $G$ (with ambient conductance tending to $1$), and an adversarially selected subgraph $\widehat{G} \subseteq G$ which retains an $\eps$-fraction of the edges of $G$, then it must still be the case that $\widehat{G}$ contains \emph{a} decent expander (one with ambient conductance $\phi' > 0$) whose size is linear in the size of $G$.

\subsection{Proof via Truncated Expander Decomposition}\label{sec:truncatedED}

As mentioned in \cref{sec:tech}, our idea to producing an expanding subgraph $\widehat{G}[B]$ is to follow a standard path in ``expander decomposition'' with two modifications. We start with our graph $\widehat{G}$ and find a poor cut. (If such a cut does not exist we are done.) Suppose we find a partition $(S,B-S)$ with few edges crossing, we recurse on the side which has a higher ``density'' of edges, according to a notion of density defined below. Next we stop as soon as sets of ``large'' volume expand, where largeness is defined with respect to the original graph $G$. This variation essentially allows our algorithm to stop after a constant number of (significant) decomposition steps. Indeed this is what is shown in \Cref{clm:findingClosureExpander}. However this does not give us any guarantee on the size of the final set $B$ that is found. This turns out to be inherent in that \Cref{clm:findingClosureExpander} does not even rely on the conductance (or even the connectedness!) of $G$ and this is certainly an essential ingredient for the Expander Extraction theorem to hold. (For e.g., if $G$ is a disjoint union of $n^{1/3}$ cliques of size $n^{2/3}$ each, then it does not have a linear sized connected subgraph, violating the theorem even with $\epsilon=1$.) It turns out however that once we incorporate the conductance of $G$, the density of $\widehat{G}[B]$ implies it must have significant volume in $G$ (see \Cref{clm:LargeDensity}) and this now suffices to ensure that $\widehat{G}[B]$ has reasonably good conductance, thereby yielding the Expander Extraction theorem. 

We use the following definition of the ``density'' of a subset of vertices:

\begin{definition}
     For graph $G = (V, E)$, subgraph $\widehat{G} = (V, \widehat{E})$ and set $B \subseteq V$, let $\rho_{G, \widehat{G}}(B) = \frac{2 |\widehat{E}[B]|}{\mathrm{Vol}_G(B)}$.
\end{definition}

\begin{claim}\label{clm:findingClosureExpander}
Let $G = (V, E)$ be a graph with $m$ edges and $n$ vertices, and let $\widehat{G} = (V, \widehat{E})$ a subgraph of $G$ with $\eps m$ edges. Now, let $\gamma > 0, \delta > 0$ be constants such that $\gamma \leq \eps \delta / 4$. 

Then, there is a set of vertices $B \subseteq V$ such that:
\begin{enumerate}
    \item \label{item:expansion} For every set $S \subseteq B$ with $\mathrm{Vol}_G(S) \geq  \delta \cdot \mathrm{Vol}_G(V)$, it is the case that \[
    |\widehat E[S, B - S]| \geq \gamma \cdot \mathrm{Vol}_G(B - S)
    .\]
    \item $\rho_{G, \widehat{G}[B]}(B) \geq \eps / 2$.
\end{enumerate}
\end{claim}

\begin{remark}
    We note that the condition (1) above implies that $\widehat{G}[B]$ is a $(\gamma,\delta)$-closure expander with respect to $G$. But as remarked earlier in the absence of any guarantees on the volume of $B$, we could potentially have $\vol_G(B) < \delta\cdot \vol_G(V)$ in which case $\widehat{G}[B]$ could even have zero edges --- indeed the notion of a $(\gamma,\delta)$-closure expander is interesting only in sets of large volume, ideally at least $2\delta\cdot \vol_G(V)$.
\end{remark}

\begin{proof}
    To start, we let $\rho_0 = \rho(V) \geq \eps$ denote the starting density of the graph $\widehat{G}$. Now, we define an iterative decomposition procedure. In iteration $i$ of our procedure we consider a graph  $G_i = (V_i, \widehat{E}_i)$. We let $\rho_i$ denote the density of this graph with respect to $G$, i.e., $\rho_i = \rho_{G, G_i}(V_i)$.

    Now, consider the following procedure: if $G_i = (V_i, \widehat{E}_i)$ does not satisfy \cref{item:expansion}, it must be the case that there is some nontrivial partition of $V_i$ into $X, Y$ such that $\mathrm{Vol}_G(X) \geq \delta \cdot \mathrm{Vol}_G(V)$, and 
    yet, $|\widehat{E}_i[X, Y]| < \gamma \cdot \mathrm{Vol}_G(Y)$. Using $\rho_{G, \widehat{G}}(X)$ to denote the average density inside $X$ (relative to $G$), and $\rho_{G, \widehat{G}}(Y)$ to denote the density inside $Y$ (relative to $G$), this means that
    \[
    \rho_i \cdot (\mathrm{Vol}_G(X) + \mathrm{Vol}_G(Y)) = 2 (|\widehat{E}_i[X]| + |\widehat{E}_i[Y]| + |\widehat{E}_i[X, Y]|)
    \]
    \[
    < \rho_{G,\widehat G}(X) \cdot \mathrm{Vol}_G(X) + \rho_{G,\widehat G}(Y) \cdot \mathrm{Vol}_G(Y) + 2\gamma \mathrm{Vol}_G(Y).
    \]

    Re-writing this, we obtain that
    \[
    \mathrm{Vol}_G(X) \cdot (\rho_{G,\widehat G}(X) - \rho_i) + \mathrm{Vol}_G(Y) \cdot (\rho_{G,\widehat G}(Y) - \rho_i + 2\gamma) > 0.
    \]

    Thus, we have two cases:
    \begin{enumerate}
        \item If $\rho_{G,\widehat G}(X) - \rho_i > 0$, then we simply recurse by setting $G_{i+1} = \widehat{G}[X]$. Note that in this setting, the density increases as $\rho_{i+1} = \rho_{G,\widehat G}(X) > \rho_i$.
        \item Otherwise, it must be the case that $\rho_{G,\widehat G}(Y) - \rho_i + 2\gamma  > 0$. In this case, we recurse on $Y$ by setting $G_{i+1} = \widehat{G}[Y]$. In this setting, the density can decrease, but $\rho_{i+1} = \rho_{G,\widehat G}(Y) > \rho_i - 2\gamma$.
    \end{enumerate}

    Importantly, the key observation is that case 2 can only occur $\leq 1 / \delta$ times: indeed, each time we find a violation of this type, we recurse on $Y$, and throw away the vertices in $X$. But, $\mathrm{Vol}_G(X) \geq \delta \cdot \mathrm{Vol}_G(V)$, and so this can only happen $\leq 1 / \delta$ times.

    By definition, when our iterative procedure terminates, it must be the case that $G_{\mathrm{final}}$ satisfies condition $1$ above.

    Thus, we see that at the end of the above iterative procedure, if we let $G_{\mathrm{final}}$ denote the final resulting graph, and let $\rho_{\mathrm{final}}$ denote the final density, it must be the case that $\rho_{\mathrm{final}} \geq \rho_0 - \frac{2\gamma}{\delta}$. By setting $\gamma \leq \eps \delta / 4$, we then obtain that $\rho_{\mathrm{final}} \geq\rho_0 - \frac{2\gamma}{\delta} > \rho_0 - \eps/2 \geq \eps/2$, as we desire.
\end{proof}

Now, we show that if we start with a \emph{good conductance expander}, then the density condition above implies that the resulting graph $G[B]$ is large:

\begin{claim}\label{clm:LargeDensity}
    Let $\eps > 0$ be given. Suppose $G = (V, E)$ is a $(1 - \eps / 100)$ ambient conductance expander and that $B \subseteq V$ has density $\rho_{G, G}(B) \geq \eps/2$. Then, it must be the case that $\mathrm{Vol}_G(B) \geq \frac{\eps}{4} \cdot \mathrm{Vol}_G(V)$.
\end{claim}

\begin{proof}
    First, because $G$ is a $(1 - \eps/ 100)$ conductance expander, it must be the case that 
    \[
    \frac{2\cdot |E| \cdot |E[B, \overline{B}]|}{\mathrm{Vol}_G(B) \cdot \mathrm{Vol}_G(\overline{B})} \geq (1 - \eps / 100).
    \]
    This implies that 
    \begin{align}\label{eq:LowerBoundCrossing}
        |E[B, \overline{B}]| \geq (1 - \eps / 100) \cdot \frac{\mathrm{Vol}_G(B) \cdot \mathrm{Vol}_G(\overline{B})}{2\cdot |E|}.
    \end{align}

    At the same time, by using the assumed density condition on $B$, we see that 
    \begin{align}\label{eq:UpperBoundCrossing}
    |E[B, \overline{B}]| = \mathrm{Vol}_G(B) - 2|E[B]| \leq \mathrm{Vol}_G(B) (1 - \eps / 2),
    \end{align}
    because $\rho_{G, G}(B) = \frac{2|E[B]|}{\mathrm{Vol_G(B)}} \geq \frac{\eps}{2}$.

    Together, \cref{eq:LowerBoundCrossing} and \cref{eq:UpperBoundCrossing} imply that 
    \[
    (1 - \eps / 100) \cdot \frac{\mathrm{Vol}_G(B) \cdot \mathrm{Vol}_G(\overline{B})}{2\cdot |E|} \leq \mathrm{Vol}_G(B) (1 - \eps / 2),
    \]
    which implies that 
    \[
    \mathrm{Vol}_G(\overline{B}) \leq \frac{2 \cdot |E| (1 - \eps/2)}{(1 - \eps / 100)} \leq \mathrm{Vol}_G(V) \cdot (1 - \eps/4).
    \]
    In particular, because $\mathrm{Vol}_G(\overline{B})  + \mathrm{Vol}_G(B)  = \mathrm{Vol}_G(V)$, we then see that 
    \[
    \mathrm{Vol}_G(B) \geq \frac{\eps}{4} \cdot \mathrm{Vol}_G(V),
    \]
    as we desire.
\end{proof}

Now, we combine the above claims to show the following:

\begin{claim}\label{clm:expanderGuarantees}
    Let $G = (V, E)$ be a graph, and let $\eps > 0$. Let $\widehat{G} \subseteq G$ be a subset of $\eps$ fraction of the edges of $G$. Suppose further that $G$ is a $(1 - \eps / 100)$ ambient conductance expander. Let $\delta = \frac{\eps}{8}$, and let $\gamma = \frac{\eps \delta}{4}$. Then there is a set $B \subseteq V$ be such that:
    \begin{enumerate}
    \item \label{item:1} For any set $S \subseteq B$ with $\mathrm{Vol}_G(S) \geq  \delta \cdot \mathrm{Vol}_G(V)$, it is the case that \[
    |E_{\widehat{G}[B]}[S, B - S]| \geq \gamma \cdot \mathrm{Vol}_G(B - S)
    .\]
    \item \label{item:2} $\rho_{G, \widehat{G}[B]}(B) \geq \eps / 2$.
    \item \label{item:3} $\mathrm{Vol}_G(B) \geq \frac{\eps}{4} \cdot \mathrm{Vol}_G(V)$. 
    \item \label{item:4} $\widehat{G}[B]$ is an $\frac{\eps^2}{32}$ ambient conductance expander with respect to $G$.
\end{enumerate}
\end{claim}

\begin{proof}
    \cref{item:1} and \cref{item:2} follow directly from \cref{clm:findingClosureExpander}. \cref{item:3} follows from \cref{clm:LargeDensity} (which uses the fact that $G$ is a good conductance expander) along with the fact that, by \cref{item:2}, $\rho_{G, G}(B) \geq \rho_{G, \widehat{G}[B]}(B) \geq \eps / 2$.

    So, it remains only to prove \cref{item:4}. For this, consider any set $S \subseteq B$. Then, the ambient conductance of the cut $S$ in $\widehat{G}[B]$ with respect to $G$ is exactly 
    \[
    \phi_{\widehat{G}[B], G}(S) = \frac{2 \cdot |E| \cdot |E_{\widehat{G}[B]}[S, B - S]|}{\mathrm{Vol}_G(S) \cdot \mathrm{Vol}_G(B  - S)}.
    \]
    We have two cases:
    \begin{enumerate}
        \item Suppose that $\mathrm{Vol}_G(S) \geq \delta \cdot \mathrm{Vol}_G(V)$. Then, it is the case that $|E_{\widehat{G}[B]}[S, B - S]| \geq \gamma \cdot \mathrm{Vol}_G(B - S)$. Then, we can see that 
        \[
         \phi_{\widehat{G}[B], G}(S) = \frac{2 \cdot |E| \cdot |E_{\widehat{G}[B]}[S, B - S]|}{\mathrm{Vol}_G(S) \cdot \mathrm{Vol}_G(B  - S)} \geq \frac{2 \cdot |E| \cdot \gamma \cdot \mathrm{Vol}_G(B - S)}{\mathrm{Vol}_G(S) \cdot \mathrm{Vol}_G(B  - S)}
        \]
        \[
        \geq \gamma \cdot \frac{2 |E|}{\mathrm{Vol}_G(S)} \geq \gamma.
        \]
        \item Otherwise, suppose that $\mathrm{Vol}_G(S) < \delta \cdot \mathrm{Vol}_G(V)$. By \cref{item:3}, $\mathrm{Vol}_G(B) \geq \frac{\eps}{4} \cdot \mathrm{Vol}_G(V)$ (hence $\mathrm{Vol}_G(B) \geq 2\delta \cdot \mathrm{Vol}_G(V)$), so we then know that $\mathrm{Vol}_G(B- S) \geq \delta \cdot \mathrm{Vol}_G(V)$. So, it is then the case that $|E_{\widehat{G}[B]}[S, B - S]| \geq \gamma \cdot \mathrm{Vol}_G(S)$. Then, we can see that 
        \[
         \phi_{\widehat{G}[B], G}(S) = \frac{2 \cdot |E| \cdot |E_{\widehat{G}[B]}[S, B - S]|}{\mathrm{Vol}_G(S) \cdot \mathrm{Vol}_G(B  - S)} \geq \frac{2 \cdot |E| \cdot \gamma \cdot \mathrm{Vol}_G(S)}{\mathrm{Vol}_G(S) \cdot \mathrm{Vol}_G(B  - S)}
        \]
        \[
        \geq \gamma \cdot \frac{2 |E|}{\mathrm{Vol}_G(B-S)} \geq \gamma.
        \]
    \end{enumerate}

    Thus, in either case, the ambient conductance of the cut $S$ in $\widehat{G}[B]$ with respect to $G$ is at least $\gamma = \frac{\eps^2}{32}$. This concludes the claim.
\end{proof}

\subsection{Putting it Together}

Finally, we now conclude with the proof of \cref{thm:graphExtraction}. We repeat the statement below for the convenience of the reader:

\GraphExtRestate*

\begin{proof}
    This follows by invoking \cref{clm:expanderGuarantees}. Indeed, \cref{item:4} of \cref{clm:expanderGuarantees} implies that $\widehat{G_B} := (B,\widehat{E}[B])$ has ambient conductance at least $\frac{\eps^2}{32}$ with respect to $G$. The size of $\widehat{E}[B]$ follows from \cref{item:2} and \cref{item:3} of \cref{clm:expanderGuarantees}: \cref{item:2} implies that 
    \[
    |\widehat{E}[B]| \geq \mathrm{Vol}_G(B) \cdot \frac{\eps}{4},
    \]
    and \cref{item:3} implies that $\mathrm{Vol}_G(B) \geq \frac{\eps}{4} \cdot \mathrm{Vol}_G(V)$. Thus, we see that 
    \[
    |\widehat{E}[B]| \geq \mathrm{Vol}_G(B) \cdot \frac{\eps}{4} \geq \frac{\eps}{4} \cdot \frac{\eps}{4} \cdot (2m) \geq \frac{\eps^2}{8} \cdot m.
    \]
    This concludes the proof of the theorem.
\end{proof}

\section{Local testing of interleaved codes: Definitions and Results}\label{sec:LocalTestingofInterleaved}

We now formally give our results for robust local testing of interleaved codes. In \cref{ssec:code-defs} we give our main definitions and formally state our main result, \cref{thm:main-ltc} on testing of interleaved codes. Then, in \cref{ssec:code-proof-of-theorem} we introduce several variants of the notion of a robust local test and state lemmas that relate their parameters and prove \cref{thm:main-ltc} assuming these lemmas. The proofs of the lemmas are deferred to \cref{sec:code-proofs}.

\subsection{Definitions and Formal Statement of Main Result} \label{ssec:code-defs}

We start by reviewing/defining some basic notions. We view strings of length $n$ over alphabet $\Sigma$ as functions $f:L \to \Sigma$ for some set $L$ of cardinality $n$. A \emph{Code} of (block) length $n$ over $\Sigma$ is a subset $C \subseteq \{f:L \to \Sigma\}$. We use $\delta(f,g) := \frac{1}{|L|}|\{u\in L \mid f(u) \ne g(u)\}|$ to denote the \emph{relative Hamming distance} between $f$ and $g$, and define $\agr(f,g)$ to be $1 - \delta(f,g)$. We say a code $C \subseteq \{f:L \to \Sigma\}$ has distance $\delta_0$ if for every $f,g \in C$ with $f \ne g$, we have $\delta(f,g) \geq \delta_0$. For a function $f:L \to \Sigma$ and set $S \subseteq L$ we let $f|_S$ denote the function from $S$ to $\Sigma$ obtained by restricting the domain of $f$ to $S$. Finally we let $\delta(f,C) = \min_{g \in C} \{\delta(f,g)\}$ and we let $\agr(f,C):= 1-\delta(f,C)$. 

We now turn to defining one of the two main concepts of codes we wish to study, namely the ``robustness'' of a ``local test''. 

\begin{definition}[$\ell$-local test, graph underlying test, expansion, local distance]
    An $\ell$-local test $T$ over a domain $L$ is a collection $R$  of constraints where for $v \in R$, the $v$-th constraint is given by a set $S_v \subseteq L$ with $|S_v| \leq \ell$ and a local code $C_v \subseteq \{f|_{S_v}: S_v \to \Sigma\}$. We say that $T$ is a \emph{test} for $C \subseteq \{f:L \to \Sigma\}$ if (1) for every $f \in C$, we have $f|_{S_v} \in C_v$ for every $v \in R$ and (2) for every $f \not\in C$ there exists a $v$ such that $f|_{S_v} \notin C_v$. The graph underlying a local test is the bipartite graph $G = (L,R,E)$ with $(u,v) \in E$ if and only if $u \in S_v$. We say the test $T$ has spectral expansion $\lambda$ if the underlying graph $G$ is a $\lambda$-spectral bipartite expander (as in \cref{def:bipartite-expander}). We say the test has local distance $\delta_\local$ if for every $v \in R$ we have $\delta(C_v) \geq \delta_\local$. We say that $T$ is a regular test if $G$ is left-regular and right-regular (i.e., for all $u,u' \in L$ we have $|\{v \in R | u \in S_v\}|=|\{v \in R | u' \in S_v\}|$, and $|S_v| = |S_{v'}|$ for all $v,v' \in R$). 
\end{definition}

When the test has strong spectral expansion ($\lambda \to 0$) then the local distance of a test gives a lower bound on the (global) distance of the code $C$. (See \cref{lem:distance of global code}.) In particular for codes of interest to this paper both $\lambda$ and $\beta_\local := 1 - \delta_\local$ tend to $0$ and in such case the global distance of $C$ tends to $1$, and all our theorems will hinge around $\lambda$ and $\beta_\local$.

In what follows we shall be interested in properties of some given test $T$ or in using a test $T$ to derive other tests $T'$ of the same locality. Thus the explicit locality of a function will not ever be a point of attention and so we will often suppress the parameter $\ell$ when studying local tests. 

The minimal goal of a test is to determine if a labeling $f:L \to \Sigma$ is a codeword. More robust features ensure that this can be done probabilistically efficiently, and possibly recursively assuming the local codes $C_v$ are themselves locally testable. 
The notion of robustness of a test aims to compare $\delta(f,C)$ with $\E_v[\delta(f|_{S_v},C)]$. To motivate the latter quantity, which we refer to as the local distance, note that if $g \in C$ minimizes $\delta(f,g)$ then $\E_v[\delta(f|_{S_v},C)] \leq \E_v[\delta(f|_{S_v},g|_{S_v})] \leq \delta(f,g) + o_\lambda(1)$, where the correction term depends on the ``sampling'' properties of the graph $G$. But the first inequality could be very loose. The following notion of an $\eps_0$-strongly robust test requires that the first inequality be tight up to an additive error of $\eps_0$. We define this formally below but with a more refined notion of labeling. 

We say a pair of labelings $f:L \to \Sigma$ and $f_\local:R \to \Sigma^\ell$ is \emph{valid} if $f_\local(v) \in C_v$ for every $v$. For a valid pair $(f,f_\local)$, define $\rej_G(f,f_\local) = \E_{v \sim R} \left[ \E_{u \in S_v} [\mathbbm{1}(f(u) \ne f_\local(v)(u)) ]\right]$ to be the rejection probability. 
Specifically we consider a pair of functions $f:L \to \Sigma$ and $f_\local:R \to \Sigma^\ell$ with $f_\local(v) \in C_v$ for every $v$ and define $\delta_\local((f,f_\local),G) := \E_{v \sim R} \left[ \E_{u \in S_v} [\mathbbm{1}(f(u) \ne f_\local(v)(u)) ]\right]$. Now note that for every $f$, the local distance $\E_v[\delta(f|_{S_v},C)]$ equals the minimum over all $f_\local$ of $\delta_\local((f,f_\local),G)$. 

\begin{definition}[Strong robust local test] For $\eps_0 \geq 0$, we say that a local test $T$ characterizing a code $C \subseteq \{f:L \to \Sigma\}$ with underlying graph $G$ is an \emph{$\eps_0$-strong robust local test} if for all $f:L \to \Sigma$ and valid $f_\local:R \to \Sigma^\ell$ we have 
$$\delta(f,C) \leq \rej_G(f,f_\local) + \eps_0,$$
where $\rej_G(f,f_\local):= \E_{v \sim R} \left[ \E_{u \in S_v} [\mathbbm{1}(f(u) \ne f_\local(v)(u)) ]\right]$. 
(Equivalently this requires $\agr(f,C) \geq \acc_G(f,f_\local) - \eps_0$ where $\acc_G(f,f_\local):= 1 - \rej_G(f,f_\local)$.)
\end{definition}

In what follows we will assume that all sets $S_v$ in a test $T$ have the same size. In such cases the acceptance probability $\acc_G(f,f_\local)$ equals
$\Pr_{(u,v) \sim E}[f(u) = f_\local(v)(u)]$ where $E$ denotes the edges of the graph $G$ underlying the test $T$. 

Next we turn to the notion of interleaved codes.

\begin{definition}[Interleaved Codes]\label{def:interleaved code}
Given a code $C\subseteq \{f:[n]\to \Sigma\}$, its $r$-wise interleaving denoted by $C^{(r)}$ is $C^{(r)} =\{F=(f_1,\dots,f_r):[n]\to \Sigma^r \mid f_i\in C ,\ \forall \ i\in [r]\} $. 
\end{definition}

If $C$ has a test $T$ for the code, then it lifts naturally to its interleaving. 

\begin{definition}[Natural test for Interleaved Codes]\label{def:interleaved code test}
Let $T$ be a test for a code $C\subseteq \{f:[n]\to \Sigma\}$ with constraints $R$ given by $(S_v,C_v)_{v \in R}$. Then the natural test for the $r$-interleaving of $C^{(r)}$, denoted $T^{(r)}$ also has constraints indexed by $v \in R$ with the $v$-th constraint being $(S_v, C_v^{(r)})$.  
\end{definition}

Note that $T^{(r)}$ has the same locality as $T$ and indeed even the same underlying graph. 

We are now ready to state our main theorem about the efficacy of the natural test for interleaved codes.

\begin{restatable}[Interleaved Testing Theorem]{theorem}{IntTestRestate}\label{thm:main-ltc}
    For every $\epsilon_0'> 0$, there exist positive $\beta,\epsilon_0$, $\lambda$ and $q_0,n_0 \in \N$ such that for all codes $C$ of length at least $n_0$ over an alphabet of size at least $q_0$, for all regular tests $T$ for $C$ and for all $r\in \N$, if $T$ is an $\epsilon_0$-strong robust local test with local distance $1-\beta$ and spectral expansion $\lambda$ then the natural test $T^{(r)}$ of $C^{(r)}$ is an $\epsilon'_0$-strong robust local test. 
    Specifically, the theorem holds for $\beta$, $\eps_0$ and $\lambda$ growing polynomially in $\eps'_0$ and $n_0$ and $q_0$ growing polynomially in $1/\eps'_0$. 
\end{restatable}

In addition to the major restriction of expansion of the underlying graph, the theorem above has two other restrictions needed for technical reasons and we comment on those below. 
The first is the restriction on the alphabet. We do believe this can be eliminated even though our current proof needs it. (The only settings where this requirement is violated involve codes with a constant ($O_{\eps'_0}(1)$) number of codewords independent of $n$.) The other restriction in the proof above is the need for regularity of the test. It is conceivable that the analysis can be extended (in a straightforward manner modulo more challenging notation) to the setting involving tests of different sizes (so $|S_v|$ varies with $v$) and some distribution on the right vertices, provided the induced distribution on left vertices is uniform. The completely general setting where distribution on the left vertices is not uniform seems beyond the reach of the current proof.

\subsection{Proof of Interleaved Testing Theorem}\label{ssec:code-proof-of-theorem}

In this section we prove the interleaved testing theorem by stating a sequence of intermediate lemmas and showing how these suffice to prove the theorem. We defer the proof of the lemmas to \cref{sec:code-proofs}. The definitions and lemmas are presented in a self-contained manner, but to understand how they will be used to prove the testing theorem, we fix some code $C_0$ with strong robust test $T_0$, and specify, after each lemma, the implication of the lemma to this test $T_0$. 

Our proofs use many related notions of local testing and establish relations among them. The central object in this sequence of analysis are ``accepting subgraphs'' of $G = (L,R,E)$. For a valid labeling pair $(f,f_\local)$ we say that a set $\widehat{E} \subseteq E$ is an accepting set
if for every $(u,v) \in \widehat{E}$ we have $f(u) =  f_\local(v)(u)$. Notice that the assumption that $\acc_G(f,f_\local)\geq \eps$ implies there is an accepting set $\widehat{E}$ of size at least $\eps\cdot |E|$. 

Our first such notion is  that of weak robustness of a test which only assures that if the local agreement is at least $\eps_1$ then the global agreement is at least $\eps_2$ for some fixed $\eps_1,\eps_2 > 0$. In other words if there is an accepting set of size at least $\eps_1 |E|$ then there is a subset $A \subseteq L$ with $|A| \geq \eps_2 |L|$ and a codeword $g \in C$ such that $f(u) = g(u)$ for all $u \in A$. 

(In what follows we will define a number of different versions of robust local tests of the form ``X robust local test'' for some feature X. In the interest of brevity we will often suppress ``robust local'' when referring to them and simply call them ``X test''.) 

\begin{definition}[$(\eps_1,\eps_2)$-weak robust local test]\label{def:wltc}
For a code $C \subseteq \{g:L \to \Sigma\}$ with test $T$ on underlying graph $G = (L,R,E)$ and for $\eps_1,\eps_2 \geq 0$, we say that $T$ is $(\eps_1,\eps_2)$-weakly robust if for all valid labeling pairs $(f,f_\local)$ with $\acc_G(f,f_\local) \geq \eps_1$ we have $\agr(f,C) \geq \eps_2$. 
\end{definition}

The following implication follows immediately from the definitions. (Later we will also prove a converse form asserting that for appropriate choices of $\eps_0,\eps_1,\eps_2$, weak tests are also strong tests.)

\begin{proposition}\label{prop:strong-to-weak}
    For every $\eps,\eps_0 > 0$, every $\eps_0$-strong robust local test $T$ is also an $(\eps,\eps-\eps_0)$-weak robust local test.
\end{proposition}

For our running test $T_0$, we apply the proposition above to conclude that it is also a weak robust regular local test. This suffices for all future steps, though the choice of parameters $\eps$ will be important.

Next we introduce a notion of  weak supported robustness of a test. (At this stage we switch to only analyzing regular tests.) This notion requires that the agreement set $A$ in the aforementioned discussion be supported by the set $\widehat{E}$ (as in every vertex in $A$ should be incident to at least one edge of $\widehat{E}$). While this condition may seem completely natural this is not a priori guaranteed by the definition and so we show below that weak tests imply (under some conditions) weak supported tests.

\begin{definition}[$(\epsilon_1,\epsilon_2)$-supported robust local test] 
For a code $C \subseteq \{g:L \to \Sigma\}$ with regular test $T$ on underlying graph $G = (L,R,E)$ and for $\eps_1,\eps_2 \geq 0$, we say that $T$ is a $(\eps_1,\eps_2)$-supported robust local test if for all valid labeling pairs $(f,f_\local)$ with accepting set $\widehat{E}$ satisfying $|\widehat{E}| \geq \eps_1 |E|$, we have that there exists $A \subseteq L$  and a codeword $g \in C$  satisfying (1) $g|_A=f|_A$, (2) $|A|\geq \eps_2|L|$; and (3) ; $A$ is in the support of $\widehat{E}$, i.e., $\forall u\in A, \exists v\in R$ such that $(u,v)\in \widehat{E}$. 
\end{definition}

\begin{restatable}[Weak to Supported robustness]{lemma}{WeakToSupportRestate}\label{lem:weakTestToWeakSupported}
    For every $\eps_1,\eps_2>0$, there exists $\eps_2',\Bglobal>0$ and $q_0$ such that the following holds for every code $C \subseteq \{g:L \to \Sigma\}$ with $|\Sigma| \geq q_0$ and distance at least $1-\Bglobal$: If $T$ is an $(\eps_1,\eps_2)$-weak robust local test for $C$, then $T$ is an  $(\eps_1,\eps_2')$-supported robust local test for $C$.   
    In particular the lemma holds for $\eps_2' = \frac{\eps_2}{2}$, $\Bglobal = \frac{\eps_2}{4}$ and $q_0 = 2\left(\frac{2e}{\eps_2}\right)^{2}$.
\end{restatable}

The lemma allows us to conclude that the running test $T_0$ is also a weak supported test. 

The next lemma is the crux of our paper and argues that weak supported tests can be converted into ``oblivious'' ones (again under some conditions). To clarify this notion, the notion of robustness thus far guaranteed a large agreement on a set $S$ for every pair $(f,f_\local)$ for which $\widehat{E}$ is accepting. But this set may itself be a function of $(f,f_\local)$. The notion of an oblivious test flips these quantifiers around and says that for every $\widehat{E}$ there is a set $S$ such that for every $(f,f_\local)$ for which $\widehat{E}$ is an accepting set, $f$ must agree with a codeword on $S$. This obliviousness of $S$ to the pairs $(f,f_\local)$ is the crux of how interleaved testing works. We introduce this notion below; state a proposition on why this helps with interleaved testing; and then state the lemma which asserts that weak supported tests lead to oblivious weak supported tests. 

\begin{definition}[$(\epsilon_1,\epsilon_2)$-oblivious robust local test] \label{def:oblivious-test}
For a code $C \subseteq \{g:L \to \Sigma\}$ with regular test $T$ on underlying graph $G = (L,R,E)$ and for $\eps_1,\eps_2 \geq 0$, we say that $T$ is an $(\eps_1,\eps_2)$-oblivious robust local test if for all $\widehat{E}\subseteq E$ satisfying $|\widehat{E}| \geq \eps_1 |E|$ there exists $A \subseteq L$ in the support of $\widehat{E}$ satisfying $|A| \geq \epsilon_2 |L|$ such that for all valid labeling pairs $(f,f_\local)$ with accepting set $\widehat{E}$ there exists $g \in C$ satisfying $f|_A = g|_A$. 
\end{definition}

The following proposition is almost immediate from the definitions, but we state it explicitly here anyway and include a proof in \cref{ssec:int-prelim}. 

\begin{restatable}{proposition}{OblvsIntrlvRestate}\label{prop:oblvs-intrlv}
    For all $\epsilon_1,\epsilon_2$, if $T$ is an $(\eps_1,\eps_2)$-oblivious robust local test for code $C$, then for all $r$, $T^{(r)}$ is an $(\eps_1,\eps_2)$-oblivious robust local test for code $C^{(r)}$. 
\end{restatable}

The proof of the next lemma shows how every supported robust local test is also an oblivious robust local test for appropriate setting of the parameters. Since specifying the parameter dependence is somewhat complex we combine this part of the proof with \cref{prop:strong-to-weak} and \cref{lem:weakTestToWeakSupported} above to show that every strong robust local test is also an oblivious robust local test. 

\begin{restatable}[Strong to Weak Oblivious]{lemma}{StrongWeakRestate}\label{lemma:StrongToWeakOblivious}
    $\forall \epsilon_1 > 0, \exists \epsilon_0>0,\epsilon_2>0,\beta_0>0,\lambda_0 > 0$,
    $q_0\in \mathbb{N}$ such that the following holds: 
    For every code $C \subseteq \{g:L \to \Sigma\}$, with $|L|\geq n_0$ and $|\Sigma|\geq q_0$,  and every regular $\epsilon_0$-strong robust local test $T$ for $C$, if $T$ has spectral expansion $\lambda_0$ and local distance $1-\beta_0$ then $T$ is also an $(\epsilon_1,\epsilon_2)$-oblivious local test for $C$. 
    Specifically, the lemma holds for $\eps_0 = \frac{\eps_1^2}{32},\eps_2= \frac{\eps_1^2}{16},\beta_0 = \frac{\eps_1^4}{2^{11}}$, $\lambda_0  = \frac{\eps_1^2}{256}$ and $q_0 = \frac{2^{13}e^2}{\eps_1^4}$.
\end{restatable}

\cref{lemma:StrongToWeakOblivious} is proved in \cref{ssec:int-str-oblvs}.
Applying the above lemma to our test $T_0$ now ensures $T_0$ is an oblivious robust local test for $C$. Combining with \cref{prop:oblvs-intrlv} we get that $T^{(r)}$ is an oblivious robust local test for $C^{(r)}$. The final step is to now show that $T^{(r)}$ is a strong robust test for $C^{(r)}$. The following lemma allows us to do this conversion, with a careful choice of quantifiers that ensures it can be used in conjunction with \cref{lemma:StrongToWeakOblivious} above. 

\begin{restatable}[Weak to strong robustness]{lemma}{WeakStrongRestate}\label{lem:weak-to-strong}
    $\forall \epsilon'_0>0$,  $\exists \epsilon_1>0$, $\forall \epsilon_2>0$, $\exists \beta_0,\lambda_0 > 0$ and $n_0, q_0 < \infty$ such that the following holds: Let $C \subseteq \{g:L \to \Sigma\}$, with $|L|\geq n_0$ and $|\Sigma|\geq q_0$, and let $T$ be an $(\epsilon_1,\epsilon_2)$-weak robust local test for $C$ with spectral expansion $\lambda$ and local distance $1-\beta_0$. Then $T$ is an $\epsilon'_0$-strong robust local test.
    Specifically the lemma holds for $\epsilon_1 = \frac{\eps'_0}{4}$ and $\beta_0 = \min\{3/4, (\eps_2)^2/16, (\eps_2\eps'_0)/16\}$, $\lambda_0 = \min\{\eps'_0/4, (\eps_2)^2/16, (\eps_2\eps'_0)/16, ((\eps_2)^2\eps'_0)/64\}$, and $q_0 = 2\left(\frac{2e}{\eps_2}\right)^2$. In particular if the relationship between $\epsilon_1$ and $\epsilon_2$ is polynomial, then the relationship between $\beta_0$ and $\lambda$ is polynomial in $\epsilon_0$.
\end{restatable}

\cref{lem:weak-to-strong} is proved in \cref{ssec:int-weak-str}.
In our setting we apply the lemma to the test $T_0^{(r)}$. Note that an oblivious test is also a weak test and so from the previous lemma we have $T_0^{(r)}$ is a weak  test. Applying \cref{lem:weak-to-strong} to $T_0^{(r)}$ we conclude it is a strong robust local test. We now prove \cref{thm:main-ltc}  (restated below), focusing on how to set the parameters.

\IntTestRestate*

\begin{proof}[Proof of \cref{thm:main-ltc}]
    Given $\eps'_0$ let $\eps_1$ be as given by \cref{lem:weak-to-strong}. For this choice of $\eps_1$, let $\eps_0,\eps_2,\beta^{(1)}_0,\lambda^{(1)}_0,n^{(1)}_0,q^{(1)}_0$ be as given by \cref{lemma:StrongToWeakOblivious}. Finally, given this choice of $\eps_2$, let $\beta^{(2)}_0,\lambda^{(2)}_0,\allowbreak n^{(2)}_0,q^{(2)}_0$ be the constants given by \cref{lem:weak-to-strong}. We prove the theorem for this choice of $\beta,\epsilon_0$ and 
    $\beta = \min\{\beta^{(1)}_0,\beta^{(2)}_0\}$,
    $\lambda = \min\{\lambda^{(1)}_0,\lambda^{(2)}_0\}$,
    $q_0 = \max\{q^{(1)}_0,q^{(2)}_0\}$, and
    $n_0 = \max\{n^{(1)}_0,n^{(2)}_0\}$.

    Specifically, note that the invoking the specific settings from \cref{lem:weak-to-strong} and \cref{lemma:StrongToWeakOblivious} leads to the following: $\eps_1 = \eps'_0/4$, $\eps_0 = \frac{\eps_1^2}{32}$, $\eps_2= \frac{\eps_1^2}{16}$, $\beta^{(1)}_0 = \frac{\eps_1^4}{2^{11}}$, $\lambda^{(1)}_0  = \frac{\eps_1^2}{256}$, $q_0 = \frac{2^{13}e^2}{\eps_1^4}$, 
    $\beta^{(2)}_0 = \min\{3/4, (\eps_2)^2/16, (\eps_2\eps'_0)/16\}$, $\lambda^{(2)}_0 = \min\{\eps'_0/4, (\eps_2)^2/16, (\eps_2\eps'_0)/16, ((\eps_2)^2\eps'_0)/64\}$, $\beta = \min\{\beta^{(1)}_0,\beta^{(2)}_0\}$ and $\lambda = \min\{\lambda^{(1}_0,\lambda^{2)}_0\}$. It can be verified that $\beta$, $\eps_0$ and $\lambda$ grow polynomially in $\eps'_0$ and $n_0$ and $q_0$ grow polynomially in $1/\eps'_0$.

    Now given a code $C \subseteq \{g: L \to \Sigma\}$ with $|L| \geq n_0$ and $|\Sigma|\geq q_0$, and an $\eps_0$-strong robust local test $T$ for $C$, \cref{lemma:StrongToWeakOblivious} shows that $T$ is an $(\eps_1,\eps_2)$-oblivious test for $C$. \cref{prop:oblvs-intrlv} now shows that for every $r$, $T^{(r)}$ is an $(\eps_1,\eps_2)$-oblivious test for $C^{(r)}$, and so in particular an $(\eps_1,\eps_2)$-weak test for $C^{(r)}$, Applying \cref{lem:weak-to-strong} to the test $T^{(r)}$ now implies that $T^{(r)}$ is an $\eps'_0$-strong robust local test for $C^{(r)}$.   
\end{proof}

\section{Proofs of Interleaved Testing Lemmas} \label{sec:code-proofs}

\subsection{Preliminaries}\label{ssec:int-prelim}

In this section we include some background material about codes that we will use and also prove some of the simpler results including \cref{lem:distance of global code}, which relates the global distance of a locally testable code to the local distance of the test, and \cref{prop:oblvs-intrlv}, showing that oblivious tests lift naturally to interleaved codes. 

\begin{proposition}[Weak Johnson bound \protect{\cite[Theorem 4.2]{GoldreichRS2000}}]\label{prop:johnson}
        Let $f \in \Sigma^n$ and let $g_1,\dots,g_M$ be all the distinct codewords of $C$ such that $\agr(f,g_j)\geq \delta\cdot n$ for all $j\in [M]$. If $\delta>\sqrt{2\beta}$ where $1-\beta$ is the distance of $C$, then $M<2/\delta$.
\end{proposition}

We now prove \cref{prop:oblvs-intrlv} which we restate below for convenience.
\OblvsIntrlvRestate*

\begin{proof}
    Let $T$ be an $(\eps_1,\eps_2)$-oblivious robust test for $C$ and let $T^{(r)}$ be the natural test arising from it for $C^{(r)}$, we show $T^{(r)}$ is an $(\eps_1,\eps_2)$-oblivious robust test for  $C^{(r)}$. Let $F=(f_1,\dots,f_r):[n]\to \Sigma$ and $F_\local=(\flocal^{(1)},\dots,\flocal^{(r)}):R \to \Clocal^k$ and let $\widehat E$ be a set of passing edges in the test $T^{(r)}$, then sense the two tests share the same underlying graph and by the definition of the two tests, it is passing for the test $T$ with $f_i$ and $\flocal^{(i)}$. From the fact that $T$ is an $(\eps_1,\eps_2)$ oblivious local test we get that for any $\widehat E$ such that $\mu(\widehat E)\geq \eps_1$, there exists $S\subseteq L$ such $\mu(S)\geq \eps_2$ and for any $f:[n]\to \Sigma$ and $\flocal :R \to \Clocal$ that pass the test on $\widehat E$, there exists $g\in C$ such that $f|_S=g|_S$. Applying this on the pairs $(f_i,\flocal^{(i)})$ we get that there are $g_1,\dots,g_r\in C$ such that $f_i|_S=g_i|_S$. Hence let $G=(g_1,\dots,g_r)$ then $g\in C^{(r)}$ and  $F|_S=G|_S$, hence $T^{(r)}$ is an $(\eps_1,\eps_2)$-oblivious robust test for  $C^{(r)}$. 
\end{proof}

The next lemma relates distance of the three codes associated with a local test $T$. Specifically let $\delta_\local:=\min_v\{\delta(C_v)\}$ denote the minimum of the distances of the local codes. Let $\delta_{\mglobal}$ denote $\delta(C)$ where $C = \{f:L \to \Sigma \mid f|_{S_v} \in C_v \ \forall \ v \in R\}$. 
Finally let $C_\mright := \{f_\local:R \to \Sigma^{\ell} \mid \exists f \in C \mbox{ s.t. } f_\local(v) = f|_{S_v} \ \forall \ v \in R \}$ and $\delta_\mright := \delta(C_\mright)$.

\begin{lemma}\label{lem:distance of global code}
Let $T$ be an $\ell$-local test for a code $C$ with the underlying graph being a $\lambda$-spectral expander. Then, we have 
$\delta_\mglobal\geq \delta_\local - \lambda$ and $\delta_\mright \geq 1 - \frac{\lambda}{\sqrt{\delta_\local}} \geq \delta_\local - \lambda$. In particular if $\delta_\local \geq 1/4$, we get $\delta_\mright \geq 1 - 2\lambda$. 
\end{lemma}
\begin{proof}
Consider two distinct codewords $c_1,c_2\in C$. For $v\in R$ let $w_i(v) = c_i|_{S_v}$ for $i \in \{1,2\}$. Now let $S \subseteq L$ be the set of coordinates where the two codewords disagree (i.e., $u \in L$ such that $c_1(u) \ne c_2(u)$). Further let $T \subseteq R$ denote the neighbors of $S$ in the underlying graph $G$. Let $\alpha = |S|/|L|$ and $\beta = |T|/|R|$. Note that $T$ is also exactly the set of vertices $v\in R$ such that $w_1(v)\ne w_2(v)$. Further note that for every $v$, we either have $w_1(v) = w_2(v)$ and so no neighbors of $v$ lie in $S$, or at least $\delta_\local$ fraction of the neighbors of $v$ lie in $S$. Thus every vertex in $T$ has at least $\delta_\local$ fraction of its neighbors in $S$. We now use this condition and the expander mixing lemma to prove that $S$ and $T$ must be large, specifically $\alpha \geq (\delta_\local - \lambda)$ and $\beta \geq 1 - \frac{\lambda}{\sqrt{\delta_\local}} \geq \delta_\local - \lambda$. (The second inequality uses $\delta_\local \leq 1$ twice to conclude $1 - \frac{\lambda}{\sqrt{\delta_\local}}\geq \delta_\local \cdot (1 - \frac{\lambda}{\sqrt{\delta_\local}}) = \delta_\local   - \sqrt{\delta_\local} \cdot \lambda \geq \delta_\local - \lambda$.) This immediately implies the lemma.

Let $d_L$ denote the degree of the left vertices in $G$ and $d_R$ denote the right degrees. 
We consider the edges from $S$ to $T$. On the one hand, by the definition of $T$ we get $E[S,R]=E[S,T]$, hence $|E[S,T]|=d_L\cdot |S|$ and so $|E[S,T]|/|E| = \alpha$.  On the other hand, as argued above at least a $\delta_\local$ fraction of the edges of $T$ are going to $S$, hence $|E[S,T]|/|E|\geq \delta_\local \cdot \beta$. Combining the two we have $\alpha \geq \delta_\local \cdot \beta$. 
Now combining with the expander mixing lemma~\cref{lem:EML} we have 
$$ \delta_\local \cdot \beta  \leq \alpha = \frac{|E[S,T]|}{|E|} \leq \alpha \beta + \lambda \sqrt{\alpha \beta}.$$

To get a lower bound on $\beta$ we use the upper bound on $|E[S,T]|$ above to get $\alpha(1-\beta) \leq \lambda \sqrt{\alpha\beta}$. 
Squaring both sides and combining with $ \delta_\local \cdot \beta\leq \alpha $ we get $\delta_\local \cdot \beta (1-\beta)^2 \leq \lambda^2 \beta$. Simplifying yields $\beta \geq 1 - \frac{\lambda}{\sqrt{\delta_\local}}$, thus yielding the desired lower bound on $|T|$. To lower bound $\alpha$ we now use $\alpha \geq \delta_\local \cdot \beta \geq \delta_\local \cdot \left(1 - \lambda/\sqrt{\delta_\local}\right) = \delta_\local - \sqrt{\delta_\local}\cdot \lambda \geq \delta_\local - \lambda$. This yields the desired lower bound on $|S|$. 
\end{proof}

\subsection{Proof of \protect\cref{lem:weakTestToWeakSupported}}\label{ssec:int-weak-support}
 We restate the lemma below for convenience. 
\WeakToSupportRestate*

\begin{proof}%
    Let $q := |\Sigma|$.
    Let $(f,f_{local})$ be a valid labeling pair and let $\widehat{E}$ be an accepting set for $(f,f_{local})$ with $|\widehat{E}|\geq \eps_1 |E|$. Let $L(\widehat{E})$ be left vertices in the support of $\widehat{E}$, i.e $L(\widehat{E}):=\{u\in L\mid \exists v\in R: (u,v)\in \widehat E\}$. For $A \subseteq L$ and $f,g:L \to \Sigma$, we use $\agr_A(f,g)$ to denote the quantity $\agr_A(f,g) = \frac{|\{u \in A \mid f(u)=g(u)\}|}{|L|}$. Note that we wish to show $\agr_{L(\widehat{E})}(f,w) \geq \eps'_2$ for some $w\in C$. We do so by showing that there exists a function $\tilde{f}$ such that $\tilde f|_{L(\widehat{E})}=f|_{L(\widehat{E})}$ and $\agr_{L\setminus L(\widehat{E})}(\tilde{f},w)\leq \frac{\eps_2}{2}$ for every $w \in C$. It follows that $\agr_{L(\widehat{E})}(f,w) = \agr(f,w)-\agr_{L\setminus L(\widehat{E})}(f,w) \geq \eps_2 - \frac{\eps_2}{2} = \frac{\eps_2}2  = \eps'_2$. 
    
    To show the existence of such a $\tilde{f}$ we pick  $\tilde{f}$ randomly by setting $\tilde{f}|_{\widehat{E}}=f|_{\widehat{E}}$ and picking $\tilde{f}(u) \in \Sigma$ uniformly and independently for $u \notin L(\widehat{E})$. By construction we have $\tilde f|_{L(\widehat{E})}=f|_{L(\widehat{E})}$ and we now argue about $\agr_{L\setminus L(\widehat{E})}(\tilde{f},w)$. 
    
    Fix $w \in C$. We have 
    \begin{align*} 
           \Pr\left[\agr_{L\setminus L(\widehat{E})}(\tilde{f},w) > \frac{\eps_2}{2}\right]  & \leq \Pr\left[\exists S \subseteq L\setminus L(\widehat{E}) \mbox{ s.t. } |S| = \frac{\eps_2}2 n \mbox{ and } \tilde{f}|_S = w|_S\right] \\
           & \leq  \binom{n}{\frac{\eps_2}2 n}\cdot q^{-\frac{\eps_2}2 n} \leq \left(\frac{2e}{\eps_2 q}\right)^{\frac{\eps_2}2 n}
    \end{align*}
    By the Singleton bound we have $|C| \leq q^{\beta n}$ (since $\delta(C) \geq (1-\beta)n$) and so taking a union bound over all $w \in C$ we get
    \begin{align*} 
           \Pr\left[\exists w \in C \mbox{ s.t. } \agr_{L\setminus L(\widehat{E})}(\tilde{f},w)  > \frac{\eps_2}{2}\right]  
           &\leq q^{\beta n} \left(\frac{2e}{\eps_2 q}\right)^{\frac{\eps_2}2 n} \\
           &= \left(\frac{1}{q^{\frac{\eps_2}2-\beta}}\cdot \left(\frac{2e}{\eps_2}\right)^{\frac{\eps_2}2}\right)^{n}   \\
           &\leq \left(\frac{1}{q^{\frac{\eps_2}4}}\cdot \left(\frac{2e}{\eps_2}\right)^{\frac{\eps_2}2}\right)^{n} \mbox{~~~~(Using $\beta \leq \eps_2/4$)}  \\   
           &=  \left(\frac{1}{q}\cdot \left(\frac{2e}{\eps_2}\right)^{2}\right)^{\frac{\eps_2}{4} n} \\  
           & < 1 \mbox{~~~~(Using $q \geq q_0 = 2\left(\frac{2e}{\eps_2}\right)^{2}$)}.  \\  
    \end{align*}
    This proves the existence of $\tilde{f}$ as desired and thus the lemma.   
\end{proof}

\subsection{Proof of \protect\cref{lemma:StrongToWeakOblivious}}\label{ssec:int-str-oblvs}

\StrongWeakRestate*

\begin{proof}
    Given $\eps_1 > 0$, let $\phi < 1$, and $\phi',\eps'$, be as given by \cref{cor:ClosureExpanderExtraction} applied with $\eps = \eps_1$. 
    Let  $\eps^{(1)}_2=\eps'/2$ and $\eps_0=\eps'/2$. 
    We apply \cref{lem:weakTestToWeakSupported} with $(\eps_1,\eps_2)_{\mathrm{\cref{lem:weakTestToWeakSupported}}} = (\eps',\eps^{(1)}_2)$ to get parameters $\eps'_2,\Bglobal$ and $q_0$.  
    Let $\eps_2 = \eps'$, $\delta = \eps'/2$, $\gamma = \phi'\cdot \delta$, and $\beta_0 = \min\{\gamma/2,\Bglobal/2\}$. Let $\lambda'_0$ be as given by \cref{lem:spectralToConductance} so that every $\lambda'_0$-spectral expander has conductance at least $\phi$. Let $\lambda_0 = \min\{\lambda'_0,\Bglobal/2\}$. 
    (Specifically that the following choices work: $\phi = 1 - \frac{\eps_1}{100}$, $\phi' = \frac{\eps_1^2}{32}$, $\eps_2 = \eps' = \frac{\eps_1^2}{16}$, 
    $\eps_0 = \eps^{(1)}_2 = \delta = \frac{\eps_1^2}{32}$, 
    $\eps'_2 = \frac{\eps_1^2}{64}$, 
    $\Bglobal = \frac{\eps_1^2}{128}$, 
    $q_0 = \frac{2^{13}e^2}{\eps_1^4} $, 
    $\gamma = \frac{\eps_1^4}{2^{10}}$, 
    $\beta_0  = \frac{\eps_1^4}{2^{11}}$, 
    $\lambda_0  = \frac{\eps_1^2}{256}$. )
    Note that these choices satisfy the following conditions that will be used in the rest of the proof: $\eps^{(1)}_2 = \eps' - \eps_0$, $\Bglobal \geq \beta_0 + \lambda_0$, and $\gamma > \beta_0$. 
       
    Let $G$ be a $\lambda_0$-spectral expander. By \cref{lem:spectralToConductance} it has conductance at least $\phi$.
    Let $\widehat{E}\subseteq E$ such that $|\widehat{E}|\geq \eps_1|E|$. By \cref{cor:ClosureExpanderExtraction} there exists $B\subseteq L \cup R$ such that $|\widehat{E}[B]|\geq \eps'\cdot |E|$ and $\widehat{G}_B=(B,\widehat{E}[B])$ is a 
    $(\gamma,\delta)$-closure expander
    with respect to $G$.
    Let $A = B \cap L$. Since every edge of $\widehat{E}[B]$ is incident to one vertex of $A$ and $G$ is left-regular, we conclude that $|A|/|L| \geq |\widehat{E}[B]|/|E| \geq \eps'$, and so $|A| \geq \eps' |L| = \eps_2 |L|$. Below we prove that for every valid labeling pair $(f,f_\local)$ for which $\widehat{E}[B]$ is accepting, there is a codeword $g \in C$ such that $g|_A = f|_A$ and this proves the lemma.

    Fix such a pair $(f,f_\local)$. Since $T$ is an $\eps_0$-strong test, by \cref{prop:strong-to-weak} it is an $(\eps,\eps-\eps_0)$-weak test for every $\eps>0$. Setting $\eps := \eps'$ and using $\eps^{(1)}_2 = \eps' - \eps_0$  yields that $T$ is $(\eps',\eps^{(1)}_2)$-weak test 
    and hence by \cref{lem:weakTestToWeakSupported} it is an $(\eps',\eps'_2)$-supported test provided $C$ has distance at least $1 - \Bglobal$ and $|\Sigma| \geq q_0$. The former is true since $\Bglobal \geq \beta_0 + \lambda_0$ by our choice of parameters. By the definition of an $(\eps',\eps'_2)$-supported test and noting that $\widehat{E}[B]$ is an accepting set for $(f,f_\local)$ of cardinality at least $\eps' |E|$ we get that there is a codeword $g \in C$ and a  set $A' \subseteq L$ supported by $\widehat{E}[B]$ with $|A'| \geq \eps'_2|E|$ such that $f|_{A'} = g|_{A'}$. Note that since $A'\subseteq L$ is in the support of $\widehat{E}[B]$, we have $A' \subseteq A$ as well. 
    In the following we show that $f|_{\cl(A')} = g|_{\cl(A')}$, where $\cl(A')$ denotes the $\gamma$-closure of $A'$ in $\widehat{G} := (B,\widehat{E}[B])$ with respect to $G$. Since $|A'| \geq \eps'|L| = (2\delta)|L|$, we get  $\vol_G(A') \geq \delta \vol_G(B \cap L)$; and since $\widehat{G}$ is a $(\gamma,\delta)$-closure with respect to $G$, we get that $\cl(A') = A$ and this proves the lemma.
    
    Finally we prove  $f|_{\cl(A')} = g|_{\cl(A')}$. We prove by induction as we add vertices one at a time to $\cl(A')$ that $(f,f_\local)$ and $(g,g_\local)$ are consistent on all vertices in $\cl(A')$, where $g_\local(v) := g|_{S_v}$ for every $v \in R$. Assume the current set is $A''$ and the next vertex to be added is $x$. If $x \in L$, then there must be at least one vertex $v \in A''$ such that $(x,v) \in \widehat{E}$. Thus we get $f(x) = f_\local(v)(x) = g_\local(v)(x) = g(x)$ and so we get $f$ and $g$ agree at $x$ as well. If $x \in R$, we use the fact that at least a $\gamma$ fraction of the neighbors of $x$ in $E$ are in $A''$ and connected to $x$ by edges of $\widehat{E}$. For all such neighbors $u$ we have $f(u) = g(u)$ by induction. And since $f_\local(x)$ agrees with $f(u)$ on all such $u$, we get that $f_\local(x)$ and $g_\local(x)$ agree on at least $\gamma > \beta_0$ fraction of their values (as functions on the domain $S_x$). Since $C_x$ has distance at least $1 - \beta_0$, we conclude $f_\local(x) = g_\local(x)$. This concludes the inductive step and thus the lemma.
\end{proof}

\subsection{Proof of \protect\cref{lem:weak-to-strong}}\label{ssec:int-weak-str}

\WeakStrongRestate*
\begin{proof}

    We start with an overview of the proof: Given an $(\eps_1,\eps_2)$-weak test $T$ we will first invoke \cref{lem:weakTestToWeakSupported} to assert it is an $(\eps_1,\eps_2')$-supported test. Now we consider a subset $\widehat{E}$ of edges that pass the test of density at least $\eps > \eps_1$ and consider all codewords that have agreement at least $\eps_2'$ with $f$ in the support of $\widehat{E}$ and argue that one of them must have $\eps-\eps_0'$ agreement. For this step, we remove from $\widehat E$ all edges incident to any left vertex that agrees with one of the codewords found of agreement at least $\eps_2'$. If we assume none has agreement $\eps-\eps_0'$ then we argue that there are still $\eps_1$ fraction of edges remaining in $\widehat{E}$, so applying the definition of the weak test, we get a new codeword with agreement $\eps_2'$ with $f$ on $\widehat{E}$ yielding the contradiction (to the assumption that all codewords of agreement $\eps_2'$ had been listed). In what follows we show how to choose parameters to implement this plan. 

    Given $\eps'_0$ we set $\eps_1 = \eps'_0/4$. Now given $\eps_2$ we set 
    $\eps'_2 = \eps_2/2$, 
    $q_0 = 2\left(\frac{2e}{\eps_2}\right)^{2}$,
    $\Bglobal = (\eps'_2)^2/2$, 
    $\beta_0 = \min\{3/4, \Bglobal/2, (\eps'_2\eps'_0)/8\}$,
    $\lambda = \min\{\eps'_0/4, \Bglobal/2, (\eps'_2\eps'_0)/8, ((\eps'_2)^2\eps'_0)/16\}$.

    Note that these choices satisfy 
    $\beta_0 \leq 3/4$, 
    $\Bglobal \leq \eps_2/4$ (using $\eps_2 < 1$), 
    $\Bglobal \geq \beta_0 + \lambda$, 
    $\eps'_2 \geq \sqrt{2\Bglobal}$, and 
    $\frac{2\lambda}{\eps'_2},
    \frac{4\lambda}{(\eps'_2)^2},
    \frac{2\beta_\local}{\eps'_2}, \eps_1 \leq \eps'_0/4$ which ensures
    $\eps'_0 -\frac{2\lambda}{\eps'_2}-\frac{4\lambda}{(\eps'_2)^2}-\frac{2\beta_\local}{\eps'_2} \geq \eps_1$. 

    Let $T$ be an $(\eps_1,\eps_2)$-weak robust local test for $C$ and $G=(L,R,E)$ be its underlying graph. Since $\Bglobal \leq \frac{\eps_2}{4}$ and $q_0 = 2\left(\frac{2e}{\eps_2}\right)^{2}$ and $\eps_2'=\eps_2/2$, we have that the preconditions of \cref{lem:weakTestToWeakSupported} are satisfied and so we may conclude that $T$ is an  $(\eps_1,\eps_2')$-supported robust local test.

    Given $\eps>0$ and a valid labeling $(f,f_\local)$ with $\acc_G(f,f_\local)\geq \eps$, let $\widehat{E}$ be the set of edges that are consistent.
    In the rest of this proof we use the notation $\mu(F):= |F|/|E|$ for a subset $F \subseteq E$ of the edges. In this notation we have $\mu(\widehat E)\geq \eps$. 
    Let $L(\widehat E)$ be the set of left vertices of positive degree in $\widehat E$.  Let $g_1,\dots,g_M$ be all codewords of $C$ such that $\agr_{L(\widehat E)}(f,g_i)\geq\eps_2'$, where $\agr_{A}(f,g_i):=\frac{|\{x\in A:f(x)=g_i(x)\}|}{|L|}$. Since the local codes have distance at least $1 - \beta_\local$ we have (by \cref{lem:distance of global code}) that $C$ has distance at least $1-\Bglobal$ for $\Bglobal = \beta_0 + \lambda$. Since $\agr_{L(\widehat E)}(f,g_i)\leq \agr(f,g_i)$ and $\eps'_2 \geq \sqrt{2\Bglobal}$ where $\Bglobal = 1-\delta_\mglobal$ we have that $M \leq 2/\eps'_2$ by \cref{prop:johnson}.
    
    If $\eps\leq \eps_0'$, the statement of the strong local test passes vacuously, so we restrict the rest of the proof to $\eps>\eps_0'$.  
    
    For $i \in [M]$ let $S_i := \{u\in L \mid f(u) = g_i(u)\}$ denote the coordinates where $f$ agrees with $g_i$, and let $\sigma_i = |S_i|/|L|$. 
    Similarly for $i\in [M]$, let $T_i = \{ v\in R \mid f_\local(v) = g_i|_{S_v}\}$ be the set of right vertices where $f_\local$ agrees with $g_i$ and let $\tau_i = |T_i|/|R|$. We want to show there exists $i\in [M]$ such that $\sigma_i\geq \eps-\eps_0'$. 

    We first prove the following claim, which is a standard extension of the usual "inclusion-exclusion" bound on list-sizes in list-decoding.
    \begin{claim}\label{clm:boundingSums}
        $\sum_i \tau_i \leq  1+\frac{4\lambda}{(\eps'_2)^2}$.
    \end{claim}

    \begin{proof}
    We trivially have $|\cup_{i=1}^M T_i| \leq |R|$. Also, by the inclusion-exclusion principle, we have $|\cup_{i=1}^M T_i| \geq \sum_{i=1}^M |T_i| - \sum_{i < j} |T_i \cap T_j| $. Since $T_i, T_j$ are the agreement locations with ${f_{\local}}$ for distinct codewords of $\Cright$, by \cref{lem:distance of global code} we have $(|T_i \cap T_j|)/|R| \leq 1-\delta_\mright\leq  2\lambda$ using $\beta \leq \beta_0 \leq 3/4$. Let $\Bright:=1-\delta_\mright$. We thus have:
            \[
          \sum_i \tau_i  \leq  \frac{|\cup_i T_i|}{|R|} + \sum_{i < j} \frac{|T_i \cap T_j|}{|R|}  
           \leq 1 + \binom{M}{2}\Bright 
          \leq 1+ \frac{M^2\Bright}{2} 
          \leq 1+\frac{2\Bright}{ (\eps'_2)^2}
          \leq 1+\frac{4\lambda}{(\eps'_2)^2},
      \]   
      where the fourth inequality uses $M \leq 2/\eps'_2$.

    \end{proof}

    Assume for contradiction that $\sigma_i<\eps-\eps'_0$ for every $i\in [M]$. Let $E'=\widehat E\setminus (\cup_i \widehat E[S_i,R])$ and let $L(E')$ be the left vertices in its support. We show below that $\mu(E') \geq \eps_1$. This immediately leads to a contradiction since this implies (by the fact that $T$ is an $(\eps_1,\eps'_2)$-supported robust test) the existence of a codeword $g_0$ with $\agr_{L(E')}(f,g) \geq \eps'_2$. Since $L(E') \subseteq L(\widehat E)$ and every point where some $g_i$ agrees with $f$ is not in $L(E')$, we have $g_0 \not\in \{g_1,\ldots,g_M\}$ yielding a new function with $\eps_2$ agreement with $f$ on $L(\widehat E)$ which contradicts the assumption that $\{g_1,\ldots,g_M\}$ is the full set of such codewords. It thus remains to prove $\mu(E') \geq \eps_1$. 
    
    We  have
    \[\mu(E')=\mu(\widehat E\setminus (\cup_i \widehat E{[S_i,R]})\geq \mu(\widehat E)-\mu(\cup_i \widehat E{[S_i, R]})= \mu(\widehat E)-\sum _{i=1}^M \mu(\widehat E[S_i,T_i]) - \sum_{i=1}^M \mu(\widehat E[S_i,\overline{ T_i}])\]
    We upper-bound each of the subtracted quantities. For the first (negated) summand we use $\widehat{E} \subseteq E$ to upper bound $\mu(E[S_i,T_i])$. 
    From \cref{lem:EML}, we get $\mu(E[S_i,T_i])\leq \mu(S_i)\cdot \mu(T_i)+\lambda=\sigma_i\cdot \tau_i+\lambda$.
    Now using the assumption $\sigma_i< \eps-\eps'_0$, we get $\mu(E[S_i,T_i])\leq \lambda + (\eps-\eps'_0)\cdot \tau_i$. Summing we get 
    \[
     \sum _{i=1}^M \mu(\widehat E{[S_i,T_i]})\leq \sum _{i=1}^M \mu(E{[S_i,T_i]})\leq M\cdot \lambda +(\eps-\eps'_0)\sum_{i=1}^M\tau_i 
     \] 
    Now using the bound $M \leq 2/\eps'_2$ applying \cref{clm:boundingSums} we get
    \[\sum_{i=1}^M\mu(\widehat E{[S_i,T_i]})\leq \frac{2\lambda}{\eps'_2}+(\eps-\eps'_0)\left(1+\frac{4\lambda}{(\eps'_2)^2}\right)\]
    
    Now we turn to the second (negated) summand. Here we use the fact that for every vertex $v \in \overline{T_i}$ there at most a $\beta_\local$-fraction of its edges can go to $S_i$ (since the codeword $f_\local(v)$ does not equal $g_i|_{S_v}$). We thus conclude $\mu(\widehat{E}[S_i,\overline{T_i}]) \leq \beta_\local (|T_i|/|R|) \leq \beta_\local$. We thus conclude $\sum_{i=1}^M \mu(\widehat E[S_i,\overline{T_i}]) \leq M\beta_\local \leq \frac{2\beta_\local}{\eps'_2}$. Thus putting the above together we get: 
\begin{align*}
 \mu(E') & \geq \epsilon -\frac{2\lambda}{\eps'_2}-(\eps-\eps'_0)\left(1+\frac{4\lambda}{(\eps'_2)^2}\right)-\frac{2\beta_\local}{\eps'_2} \\
&  = \eps'_0 -\frac{2\lambda}{\eps'_2}-\frac{4(\eps-\eps'_0)\lambda}{(\eps'_2)^2}-\frac{2\beta_\local}{\eps'_2} \\
& \geq \eps'_0 -\frac{2\lambda}{\eps'_2}-\frac{4\lambda}{(\eps'_2)^2}-\frac{2\beta_\local}{\eps'_2}  \\
& \geq \eps_1,   
\end{align*}
 where the third line uses $\epsilon - \eps'_0 \leq 1$ and the final inequality is ensured by our choice of parameters. This concludes the proof of the lemma.

\end{proof}

\newpage

{\small 
  \bibliographystyle{prahladhurl}
  \bibliography{interleaved-bib.bib}
}

\end{document}